\documentclass[twocolumn,aps,a4paper,superscriptaddress]{revtex4-2}
\usepackage{kpfonts}
\usepackage{amsmath}
\usepackage{amssymb}
\usepackage{times}
\usepackage{graphicx}
\usepackage[colorlinks,linkcolor=blue,citecolor=blue,urlcolor=blue,breaklinks]{hyperref}
\usepackage[normalem]{ulem}
\usepackage{enumitem}
\usepackage{xcolor}
\usepackage{slashed}
\definecolor{verdescuro}{RGB}{0,110,40}
\definecolor{VERDESCURO}{RGB}{0,110,40} 
\newcommand{\nuovo}[1]{{\color{verdescuro}#1}}
\newcommand{\be}{\begin{equation}}
\newcommand{\ee}{\end{equation}}
\newcommand{\bea}{\begin{eqnarray}}
\newcommand{\eea}{\end{eqnarray}}

\def\a{\alpha}
\def\b{\beta}
\def\g{\gamma}

\def\d{\delta}
\def\D{\Delta}

\def\th{\theta}

\def\m{\mu}
\def\n{\nu}

\def\P{\Pi}
\def\s{\sigma}
\def\S{\Sigma}

\def\vf{\varphi}
\def\F{\Phi}

\def\w{\omega}

\def\q{\psi}
\def\Q{\Psi}

\def\bla{{\mathbf a}}

\def\blk{{\mathbf k}}

\def\bln{{\mathbf n}}

\def\blp{{\mathbf p}}
\def\blq{{\mathbf q}}
\def\blr{{\mathbf r}}

\def\blx{{\mathbf x}}

\def\blP{{\mathbf P}}

\def\blR{{\mathbf R}}

\def\blU{{\mathbf U}}

\def\callP{\mbox{$\mathcal{P}$}}

\def\iif{\infty}
\def\bra{\langle}
\def\ket{\rangle}

\def\1op{\hat{\mathbbm{1}}}
\def\nn{\nonumber}

\begin{document}
\renewcommand{\dbltopfraction}{0.95}
\renewcommand{\textfraction}{0.05}
\setcounter{dbltopnumber}{2}


\title{{\em Ab Initio} Many Body Perturbation Theory of 
Electrons and Phonons with Cubic Anharmonicity}  

\author{Alessandro Moreci}
 \author{Enrico Perfetto}%
\author{Gianluca Stefanucci}%
 \affiliation{Dipartimento di Fisica, Universit{\`a} di Roma Tor Vergata, Via della Ricerca Scientifica 1,
00133 Rome, Italy}
\affiliation{INFN, Sezione di Roma Tor Vergata, Via della Ricerca Scientifica 1, 00133 Rome, Italy}

\begin{abstract}
We extend the {\em ab initio} many-body theory of electrons and phonons, 
previously formulated within the harmonic approximation, to include 
cubic anharmonicity. Starting from the full electron-nuclear 
Hamiltonian and expanding around equilibrium, we derive an 
electron-phonon Hamiltonian featuring the bare (frozen-electron) 
dynamical matrix and three-phonon interaction, in contrast to the 
textbook first-principles Hamiltonian, which involves Born–Oppenheimer 
(BO) quantities. 
We show that the textbook Hamiltonian leads to multiple 
counting of diagrams when the electron-phonon interaction is treated 
beyond leading order, and that, even at leading order, it reproduces 
the {\em ab initio} results only in the static limit.  
We then resum the phonon self-energy diagrams in terms of 
irreducible vertices and kernels, identifying three distinct 
contributions associated with cubic anharmonicity: 
three-phonon scattering with a dynamically 
renormalized vertex; electron-phonon scattering with an 
anharmonically corrected, nonlocal coupling; 
and a Debye–Waller channel in which an electron scatters by 
exchanging two phonons. From the resulting self-energy,
we derive coupled Boltzmann equations for 
phonons and electrons, highlighting the need to include the 
Debye–Waller channel alongside the conventional three-phonon and 
Fan–Migdal processes for a consistent treatment of cubic 
anharmonicity. Notably, the Debye–Waller channel has the same 
quadratic scaling with the number of $k$-points as GW scattering 
rates.      
\end{abstract}

\maketitle

\section{Introduction}

The concept of phonons as quasiparticles representing independent 
excitations of the nuclear lattice has proven highly successful over 
the past century. However, a formal {\em ab initio} many-body framework, directly 
derivable from the underlying electron–nuclear Hamiltonian, has only 
recently been established within the harmonic 
approximation~\cite{stefanucci_in-and-out_2023,giustino_electron-phonon_2017}.    
The availability of such a framework
enables not only the assessment of approximate treatments but also 
their systematic improvement. 
Several foundational consequences have already followed.
One such consequence concerns the phonon linewidth, for which an exact 
expression in terms of the dynamically screened electron-phonon (e-ph) coupling 
and the polarization function, both admitting a diagrammatic 
expansion, is now available~\cite{stefanucci_exact_2025}, 
and reduces to earlier formulations at leading 
order~\cite{allen_neutron_1972,grimvall_the-electron-phonon_1981,calandra_adiabatic_2010,berges_phonon_2023,caldarelli_variational_2025}.
A second consequence concerns the coupling of electrons with coherent 
phonons, where an unconventional 
screening of the e–ph 
interaction has been 
identified~\cite{stefanucci_first-principles_2025}, highlighting a 
potential issue 
in phenomenological 
models~\cite{bron_picosecond_1986,merlin_generating_1997,dekorsy_coherent_2000,juraschek_sum-frequency_2018,zhai_coherent_2024}. 
Further implications include the appearance 
of the bare~\cite{stefanucci_first-principles_2025}, 
rather than 
dressed~\cite{sio_ab-initio_2019,lafuente_unified_2022,lafuente_ab-initio_2022}, 
e-ph interaction in the equation governing polaron formation, as well 
as the need to modify the excitonic Bloch equations~\cite{thranhardt_quantum_2000,selig_exciton_2016,brem_exciton_2018} to avoid 
overscreening of the e-ph interaction~\cite{stefanucci_excitonic_2025}.           

The harmonic {\em ab initio} theory of electrons and phonons rests on 
the assumption that quantum and classical fluctuations of the nuclei 
around their equilibrium positions are small compared with the 
average interatomic distance. This condition is 
not satisfied in many physical situations, necessitating the 
inclusion of anharmonic (or nonlinear) effects. Depending on their 
strength, these effects may be treated perturbatively or require 
nonperturbative approaches. Nonperturbative 
treatments of anharmonicity are essential near dynamical 
instabilities or at high temperatures. 
Methods to address such regimes have been developed over the last 
decade, 
although they remain largely limited to phonon-only (i.e., electron-independent)
descriptions~\cite{hellman_lattice_2011,errea_anharmonic_2014,tadano_self-consistent_2015,errea_approaching_2016,bianco_second-order_2017,zacharias_anharmonic_2023}.  

Weak anharmonicity is usually accounted for by including low-order 
terms in the expansion of the Born–Oppenheimer (BO) energy around the 
equilibrium nuclear positions. 
Cubic terms in the nuclear displacements introduce three-phonon 
processes, which provide sizable corrections to phonon energies and 
lifetimes~\cite{debernardi_anharmonic_1995,paulatto_anharmonic_2013}, 
whereas quartic terms are crucial for stabilizing the 
lattice~\cite{errea_anharmonic_2014,bianco_second-order_2017,souvatzis_entropy_2008}.          
More recently, these nonquadratic contributions have also been shown to provide a handle for controlling lattice 
dynamics~\cite{forst_nonlinear_2011,subedi_theory_2014,caruso_quantum_2023} and for inducing phases such as 
superconductivity, magnetism, and 
ferroelectricity~\cite{mankowsky_nonlinear_2014,subedi_proposal_2015,radelli_breaking_2018,shin_dynamical_2020,disa_engineering_2021}.
We emphasize, however, that the equations of motion underlying these 
descriptions, and the anharmonic coupling strengths entering them, 
are not derived from 
the fundamental electron–nuclear Hamiltonian.       

In this work, we extend the {\em ab initio}  theory of electrons and phonons 
developed in Ref.~\cite{stefanucci_in-and-out_2023} to include weak 
anharmonicity. We focus on cubic terms in the nuclear displacements, 
since higher-order terms can be incorporated in a similar fashion. 
Our first-principles derivation reveals that identifying the 
three-phonon scattering amplitude with the third derivative of the BO 
energy leads to multiple counting whenever e-ph interactions 
are treated beyond low-order perturbation theory. This exposes a 
foundational inconsistency in textbook e-ph Hamiltonians with 
anharmonic couplings, which are therefore justified only at leading 
order. Furthermore, we show that Debye–Waller scattering, in 
which an electron emits or absorbs two phonons, also contributes to 
cubic anharmonicity. We derive the corresponding scattering rates, 
which must be included in the Boltzmann equations alongside those 
arising from three-phonon scattering processes.         

The paper is organized as follows. In Section~\ref{aihamsec} we 
derive the {\em ab initio} 
Hamiltonian with cubic anharmonicity and compare it with the textbook 
one. The main difference is that the former contains the bare 
couplings, whereas the latter contains the Born-Oppenheimer (BO) 
ones. In Section~\ref{bareBOsec} we relate the bare and BO couplings through density 
response functions. In Section~\ref{secDC} we present the diagrammatic expansion 
of the phonon self-energy and show that the textbook Hamiltonian 
leads to multiple counting of diagrams when going beyond the leading order. 
In Section~\ref{secexact} we resum the 
self-energy diagrams in terms of irreducible vertices and kernels. 
In Section~\ref{secBE} we 
evaluate the irreducible vertices and the screening in the static 
limit to derive the corresponding Boltzmann equations for phonons and 
electrons. Conclusions are drawn in Section~\ref{consec}, and technical details 
on the self-energies in momentum space are given in 
Appendix~\ref{blochapp}.                 

\section{Ab Initio Hamiltonian with Cubic Anharmonicity}
\label{aihamsec}

We consider a crystal and let $\hat{\blR}_{i}$ and 
$\hat{\blP}_{i}$ be the position and momentum operators 
of nucleus $i$, and  $\hat{\q}(\blx=\blr\s)$ be the  
field operator for electrons in position $\blr$ and spin $\s$. 
The nonrelativistic Hamiltonian of the crystal then reads
\begin{align}
\hat{H}&=\sum_{i}\frac{\hat{P}_{i}^{2}}{2M_{i}}+
\int d\blx \,
\hat{\q}^{\dag}(\blx)
\Big[-\frac{\nabla^{2}}{2}+V(\blr,\hat{\blR})
\Big]\hat{\q}(\blx)
\nn\\
&+E_{n-n}(\hat{\blR})+\hat{H}_{e-e}.
\label{elnufull}
\end{align}
Here, $\hat{P}_{i}^{2}=\hat{\blP}_{i}\cdot \hat{\blP}_{i}$ denotes 
the squared momentum operator for nucleus $i$, and $\int d\blx\equiv 
\sum_{\s}\int d\blr$. The term 
$V(\blr,\hat{\blR})= -\sum_{i}Z_{i}
v(\blr,\hat{\blR}_{i})$ represents the electron–nuclear interaction 
potential, while $E_{n-n}(\hat{\blR})= \frac{1}{2}\sum_{i\neq j}Z_{i}Z_{j}
v(\hat{\blR}_{i},\hat{\blR}_{j})$  corresponds 
to the nuclear–nuclear interaction Hamiltonian. Finally, 
$\hat{H}_{e-e}$ denotes the electron–electron interaction Hamiltonian. 

\subsection{Textbook Formulation}

Although there is unanimous consensus that Eq.~(\ref{elnufull}) is the {\em ab initio} 
Hamiltonian for electrons and nuclei, it has rarely served as the 
starting point for deriving the low-energy Hamiltonian for electrons 
and phonons.       
The textbook e-ph Hamiltonian is obtained 
by (i) replacing the nuclear–nuclear interaction energy  
$E_{n-n}(\hat{\blR})$ in Eq.~(\ref{elnufull}) with the BO 
energy $E_{BO}(\hat{\blR})$, without further justification, 
and (ii) expanding the 
electron–nuclear interaction potential $V$ to order $n$ while 
expanding the BO 
energy $E_{BO}$ to order $n+1$ in the nuclear displacements. 

We now show that both (i) and (ii) indeed underlie the e–ph 
Hamiltonian commonly found in the literature.  
Let $\blR^{0}_{i}$ be the equilibrium position of {nucleus} $i$ and 
$\hat{\blU}_{i}\equiv \hat{\blR}_{i}-\blR^{0}_{i}$ be the 
corresponding nuclear 
displacement operator. The expansion of $V$ and $E_{BO}$ reads
\begin{widetext}
	\begin{align}
	V(\blr, \hat{\blR}) &=
	V(\blr, \blR^{0})
	+ \sum_{i\alpha} 
	\frac{\partial V(\blr, \blR)}{\partial R_{i\alpha}} 
	\bigg|_{\blR^{0}} \hat{U}_{i\alpha} 
	+ \frac{1}{2} \sum_{i\alpha j\beta} 
	\frac{\partial^2 V(\blr, \blR)}{\partial R_{i\alpha} \partial 
	R_{j\beta}} \bigg|_{\blR^{0}} \hat{U}_{i\alpha} \hat{U}_{j\beta}
 + \frac{1}{6} \sum_{i\alpha j\beta k\gamma} 
	\frac{\partial^3 V(\blr, \blR)}{\partial R_{i\alpha} \partial 
	R_{j\beta} \partial R_{k\gamma}} \bigg|_{\blR^{0}} 
	\hat{U}_{i\alpha} \hat{U}_{j\beta} \hat{U}_{k\gamma}+\ldots
\label{expansionVrR}
\\
	E_{BO}(\hat{\blR})&= 
	 \frac{1}{2} \sum_{i\alpha j\beta} \frac{\partial^2 
	 E_{BO}(\blR)}{\partial R_{i\alpha} \partial R_{j\beta}} \bigg|_{\blR^{0}} \hat{U}_{i\alpha} \hat{U}_{j\beta} +
  \frac{1}{6} \sum_{i\alpha j\beta k\gamma} \frac{\partial^3 
  E_{BO}(\blR)}{\partial R_{i\alpha} \partial R_{j\beta} \partial R_{k\gamma}} \bigg|_{\blR^{0}}
  \hat{U}_{i\alpha} \hat{U}_{j\beta} \hat{U}_{k\gamma}+\ldots
 \label{expansionEBO}
\end{align}
\end{widetext}
where we use that, by construction, the first derivative of $E_{BO}$ 
vanishes at $\blR=\blR^{0}$. The Greek indices $\a,\b,\g\ldots$ 
specify the Cartesian components of the vectors.

The first term in 
Eq.~(\ref{expansionVrR}) is the classical potential generated by 
a distribution of clamped nuclei: 
\begin{align}
V(\blr)\equiv V(\blr, \blR^{0}).
\end{align}
The derivatives of $V$ determine the couplings between electrons and 
phonons. The bare e-ph coupling  
\begin{align}
g_{i\alpha}(\blr)\equiv 	\frac{\partial V(\blr, \blR)}{\partial R_{i\alpha}} 
	\bigg|_{\blR^{0}}
\label{bareg}
\end{align}	
describes electron scattering accompanied by the emission or 
absorption of a single phonon.  The bare Debye--Waller coupling 
\begin{align}
g^{DW}_{i\alpha j\beta}(\blr)\equiv 	\frac{\partial^2 V(\blr, \blR)}{\partial R_{i\alpha} \partial 
	R_{j\beta}} \bigg|_{\blR^{0}}
\label{baregdw}
\end{align}	
describes electron scattering involving the simultaneous emission or 
absorption of two phonons, and higher-order derivatives correspond to 
processes involving more phonons.  

Turning to the expansion of $E_{BO}$, the leading term is the 
so-called dynamical matrix 
\begin{align}
K^{BO}_{i\a j\b}=\frac{\partial^2 
E_{BO}(\blR)}{\partial R_{i\alpha} \partial R_{j\beta}} 
\bigg|_{\blR^{0}},
\label{bodm}
\end{align}
from which the BO phonon frequencies are obtained as the square roots 
of the eigenvalues of the mass-weighted matrix 
$K^{BO}_{i\a j\b}/\sqrt{M_{i}M_{j}}$. 
The 
second term
\begin{align}
\Q^{BO}_{i\a j\b k\g}=\frac{\partial^3 
  E_{BO}(\blR)}{\partial R_{i\alpha} \partial R_{j\beta} \partial R_{k\gamma}} \bigg|_{\blR^{0}}
\label{bophph}
\end{align}
is commonly interpreted as the scattering amplitude for the 
three-phonon processes.

As anticipated, the replacement $E_{n-n}\to E_{BO}$ in Eq.~(\ref{elnufull}) and 
the subsequent expansion of $V$ and $E_{BO}$ as in 
Eqs.~(\ref{expansionVrR}) and (\ref{expansionEBO}) 
leads to the textbook e-ph Hamiltonian
\begin{align}
\hat{H}_{\rm txb}&=\int d\blx 
\hat{\q}^{\dag}(\blx)
\Big[-\frac{\nabla^{2}}{2}+V(\blr)
\Big]\hat{\q}(\blx)+\hat{H}_{e-e}\nn\\&
+\sum_{i\a}\frac{\hat{P}_{i\a}^{2}}{2M_{i}}
+ \sum_{i\alpha j\beta}\frac{K^{BO}_{i\a j\b}}{2} \hat{U}_{i\alpha} 
\hat{U}_{j\beta}
\nn\\
&+ \int d\blx \Big[\sum_{i\alpha} 
	g_{i\alpha}(\blr) \hat{U}_{i\alpha} 
	+  \sum_{i\alpha j\beta} \frac{g^{DW}_{i\alpha j\beta}(\blr)}{2}
	 \hat{U}_{i\alpha} 
	\hat{U}_{j\beta}+\ldots\Big]\hat{n}(\blx)
\nn\\
&+ \sum_{i\alpha j\beta k\gamma} \frac{\Q^{BO}_{i\a j\b k\g}}{6}
  \hat{U}_{i\alpha} \hat{U}_{j\beta} \hat{U}_{k\gamma}+\ldots
\label{Hstd}
\end{align}
with $\hat{n}(\blx)=\hat{\q}^{\dag}(\blx)\hat{\q}(\blx)$ the electron 
density operator. The harmonic approximation corresponds to retaining
only the e-ph coupling $g$ (first-order expansion of $V$) and the 
dynamical matrix $K^{BO}$ (second-order expansion of $E_{BO}$).

The inconsistency of the textbook formulation is manifest in 
Eq.~(\ref{Hstd}). The couplings obtained from derivatives of 
$E_{BO}$, such as $K^{BO}$, $\Q^{BO}$, etc., are already renormalized by the 
electrons. Consequently, perturbative treatments beyond the leading order 
give rise to multiple counting, see Sec.~\ref{secDC}. A further indication of the 
problematic nature of Eq.~(\ref{Hstd}) is that the time derivatives
of the nuclear momenta do not vanish in equilibrium. According 
to the Ehrenfest theorem
\begin{align}
\frac{d}{dt}\bra \hat{P}_{i\a}\ket&=-i\bra[\hat{P}_{i\a},\hat{H}_{\rm 
txb}]\ket
\nn\\
&=-\sum_{j\b} K^{BO}_{i\a j\b} \bra \hat{U}_{j\b}\ket-
\sum_{j\b k\g}  \frac{\Psi^{BO}_{i\a j\b k\g}}{2} \langle 
\hat{U}_{j\b}\hat{U}_{k\g}\rangle-\ldots
\nn\\
&-\int d\blx \Big[g_{i\a}(\blr)\langle \hat{n}(\blx)\rangle+
\sum_{j\b} \ g^{DW}_{i\a j\b}(\blr) \langle  \hat{n}(\blx) 
\hat{U}_{j\b}\rangle+\ldots\Big].
\label{eomP}
\end{align}
Here, $\bra \hat{O}\ket\equiv{\rm Tr}\big[\hat{\rho}\,\hat{O}\big]$ 
denotes the average of the operator $\hat{O}$ over the density matrix 
$\hat{\rho}$ of the system.    
In equilibrium, the averages $\bra 
\hat{U}_{i\a}\ket=0$, but all remaining terms 
are, in general, nonzero. 

All couplings in $\hat{H}_{\rm txb}$
can be computed from first principles using density functional 
perturbation 
theory~\cite{gonze_dielectric_1992,gonze_dynamical_1997,baroni_phonons_2001}, 
the $2n+1$ 
theorem~\cite{gonze_density_1989,debernardi_third-order_1994,deinzer_ab-initio_2003}, 
or finite-difference 
methods~\cite{kresse_ab-initio_1995,togo_distributions_2015}.
Yet $\hat{H}_{\rm txb}$ itself is not the {\em ab initio} 
Hamiltonian, and therefore all observable quantities obtained from it 
should be scrutinized for potential inconsistencies.
	
\subsection{{\em Ab Initio} Formulation}

To derive the {\em ab initio} Hamiltonian for electrons and phonons  
beyond the harmonic approximation, we Taylor expand the Hamiltonian 
in Eq.~(\ref{elnufull}) around the equilibrium nuclear positions 
$\mathbf{R}^{0}$ {\em and} the equilibrium electronic density $n^{0}(\mathbf{x})$. 
As pointed out in 
Ref.~\cite{stefanucci_in-and-out_2023}, 
nuclear displacements and electronic density fluctuations  
are not independent: small displacements require small forces, which 
in turn constrain the electronic density fluctuations.

The expansion of the electron--nuclear potential $V$ has already been performed in 
Eq.~(\ref{expansionVrR}). For later purposes we introduce the 
short-hand notation
\begin{align}
g^{(3)}_{i\alpha j\beta k\gamma}(\blr)=
\frac{\partial^3 V(\blr,\blR)}{\partial R_{i\alpha} \partial 
R_{j\beta} \partial R_{k\gamma}} \bigg|_{\blR^{0}}
\end{align}
for the third derivative. The expansion of the nuclear--nuclear
interaction Hamiltonian reads
\begin{widetext}
\begin{align}
E_{n-n}(\hat{\blR}) & = \sum_{i\alpha} \frac{\partial E_{n-n}(\blR)}{\partial 
	R_{i\alpha}} \bigg|_{\blR^{0}} \hat{U}_{i\alpha} 
	+ \frac{1}{2} \sum_{i\alpha j\beta} \frac{\partial^2 
	E_{n-n}(\blR)}{\partial R_{i\alpha} \partial R_{j\beta}} 
	\bigg|_{\blR^{0}} \hat{U}_{i\alpha} \hat{U}_{j\beta}  
	+ \frac{1}{6} \sum_{i\alpha j\beta k\gamma} \frac{\partial^3 
	E_{n-n}(\blR)}{\partial R_{i\alpha} \partial R_{j\beta} \partial 
	R_{k\gamma}} \bigg|_{\blR^{0}} \hat{U}_{i\alpha} \hat{U}_{j\beta} 
	\hat{U}_{k\gamma} +\ldots
\label{expansionEnn}
\end{align} 
\end{widetext}
Unlike the expansion of $E_{BO}$ in Eq.~(\ref{expansionEBO}), the 
linear term in the expansion of $E_{n-n}$ does not vanish. 

Substituting Eqs.~(\ref{expansionVrR}) and (\ref{expansionEnn}) into 
the Hamiltonian for electrons and nuclei 
in Eq.~(\ref{elnufull}), and retaining 
terms up to cubic order in the fluctuation operators 
$\hat{U}_{i\alpha}$ and $\Delta \hat{n}(\mathbf{x}) \equiv 
\hat{n}(\mathbf{x}) - n^{0}(\mathbf{x})$, we obtain the {\em ab initio} 
Hamiltonian for 
electrons and phonons with cubic anharmonicity
\begin{align}
\hat{H}_{\rm ai} &=\int d\blx 
\hat{\q}^{\dag}(\blx)
\Big[-\frac{\nabla^{2}}{2}+V(\blr)
\Big]\hat{\q}(\blx)+\hat{H}_{e-e}
\nn\\
&+\sum_{i\a} 
\frac{\hat{P}_{i\a}^2}{2M_i}+\sum_{i\alpha} \Theta^0_{i\alpha} \hat{U}_{i\alpha}
+\sum_{i\alpha j\beta} \frac{K^0_{i\alpha j\beta}}{2} \hat{U}_{i\alpha} \hat{U}_{j\beta}
\nn\\
&+ \int d\blx \Big[\sum_{i\alpha} 
g_{i\alpha}(\blr) \hat{U}_{i\alpha} 
+  \sum_{i\alpha j\beta} \frac{g^{DW}_{i\alpha j\beta}(\blr)}{2}
\hat{U}_{i\alpha} 
\hat{U}_{j\beta}\Big]\D\hat{n}(\blx)
\nn\\
&+ \sum_{i\alpha j\beta k\gamma}  \frac{\Psi^0_{i\alpha j\beta k\gamma}}{6}
\hat{U}_{i\alpha} \hat{U}_{j\beta} \hat{U}_{k\gamma} .
\label{HEN2}
\end{align}
In this Hamiltonian 
\begin{align}
\Theta^0_{i\alpha}\equiv \frac{\partial E_{n-n}(\blR)}{\partial 
R_{i\alpha}} \bigg|_{\blR^{0}} 
+ \int d\blx \, g_{i\alpha}(\blr) n^{0}(\blx)
\end{align}
acts like a restoring force on the nuclei,
\begin{align}
K^0_{i\alpha j \beta}=  
\frac{\partial^2 E_{n-n}(\blR)}{\partial R_{i\alpha} 
\partial R_{j\beta}} \bigg|_{\blR^{0}} 
+ \int d\blx \, g^{DW}_{i\alpha j\beta}(\blr) n^{0}(\blx) 
\label{0dm}
\end{align}		
is the dynamical matrix at frozen 
electrons~\cite{stefanucci_first-principles_2025}, and 
\begin{align}
\Psi^0_{i\alpha j\beta k\gamma}= 
\frac{\partial^3 E_{n-n}(\blR)}{\partial R_{i\alpha} \partial 
R_{j\beta} \partial R_{k\gamma}} \bigg|_{\blR^{0}} 
+ \int d\blx \, g^{(3)}_{i\alpha j\beta k\gamma}(\blr) n^{0}(\blx) 
\label{0phph}
\end{align}
is the three-phonon scattering amplitude at frozen 
electrons. Henceforth, we refer to $K^0$ and $\Psi^0$ as the {\em 
bare} dynamical matrix and phonon-phonon (ph-ph) coupling 
respectively.

Following Ref.~\cite{stefanucci_in-and-out_2023}, we  use the
equilibrium condition $\frac{d}{dt}\bra \hat{P}_{i\a}\ket=-i
\bra[\hat{P}_{i\a},\hat{H}_{\rm 
ai}]\ket_{0}=0$, along with $\bra 
\hat{U}_{i{\a}}\ket_{0}=\bra\D\hat{n}(\blx)\ket_{0}=0$, 
to express the restoring force in terms of equilibrium 
correlators
\begin{align}
	\Theta^0_{i\a}&=
	- \sum_{j \beta}\int d\blx \ g^{DW}_{ i\alpha j \beta}(\blr) 
	\langle \Delta \hat{n}(\blx) \hat{U}_{ j \beta}\rangle_{0} 
	\nn\\
	&-\frac{1}{2}\sum_{j \beta k\g}  
	\Psi^0_{i\alpha j \beta k\g} \langle \hat{U}_{j \beta } 
	\hat{U}_{k\g}\rangle_{0},
	\label{klin1}
\end{align}
where the subscript ``0'' in $\bra\ldots\ket$ indicates that the averages are taken in equilibrium.
Substituting Eq.~(\ref{klin1})
into Eq.~(\ref{HEN2}), the {\em ab initio} Hamiltonian can 
equivalently be written as
\begin{align}
\hat{H}_{\rm ai} &=\int d\blx 
\hat{\q}^{\dag}(\blx)
\Big[-\frac{\nabla^{2}}{2}+V(\blr)
\Big]\hat{\q}(\blx)+\hat{H}_{e-e}
\nn\\
&+\sum_{i\a} 
\frac{\hat{P}_{i\a}^2}{2M_i}
+\sum_{i\alpha j\beta} \frac{K^0_{i\alpha j\beta}}{2} \hat{U}_{i\alpha} \hat{U}_{j\beta}
\nn\\&+\int d\blx \sum_{i\alpha} 
g_{i\alpha}(\blr) \hat{U}_{i\alpha} \D\hat{n}(\blx)
\nn\\
&+ \int d\blx  \sum_{i\alpha j\beta} \frac{g^{DW}_{i\alpha j\beta}(\blr)}{2}
\hat{U}_{i\alpha} \Big(
\hat{U}_{j\beta}\D\hat{n}(\blx)-2 
\bra \hat{U}_{j\beta}\D\hat{n}(\blx)\ket_{0}\Big)
\nn\\
&+ \sum_{i\alpha j\beta k\gamma}  \frac{\Psi^0_{i\alpha j\beta k\gamma}}{6}
\hat{U}_{i\alpha}\Big( \hat{U}_{j\beta} \hat{U}_{k\gamma} 
-3  \bra\hat{U}_{j\beta} \hat{U}_{k\gamma}\ket_{0}\Big).
\label{HEN3}
\end{align}
The first three lines correspond to the harmonic Hamiltonian derived in 
Ref.~\cite{stefanucci_in-and-out_2023}. The last two lines are 
explicitly cubic in the fluctuation operators and, as such, 
provide the {\em ab initio} form of the anharmonic interaction.
Notice that no 
BO quantity appears in $\hat{H}_{\rm ai}$. A key 
advantage of Eq.~(\ref{HEN3}) is that linear terms in the fluctuation 
operators no longer appear. This 
makes Eq.~(\ref{HEN3}) a convenient starting point for 
many-body       
perturbation theory. 

To avoid confusion with standard terminology in the literature, we 
clarify how the adjectives {\em harmonic} and {\em anharmonic} are used throughout 
this work.   
They refer exclusively to the order of the terms in the 
Hamiltonian with respect to the fluctuation operators: 
a term is harmonic if it is quadratic in these operators 
(e.g., the terms in the second and third lines of 
Eq.~(\ref{HEN3})), and (cubic) anharmonic if it is cubic
(e.g., the terms in the fourth and fifth lines 
of Eq.~(\ref{HEN3})), and so on for higher order terms.                 
This classification differs from that adopted by other authors, who 
use the adjective anharmonic also to denote corrections  beyond the leading quadratic order in the e–ph 
coupling  $g$. 
In contrast, we regard corrections of order 
$g^{n}$, $n>2$, as higher-order contributions within the harmonic theory, 
since they do not involve genuinely anharmonic couplings such as    
$g^{DW}$ and $\Q^{0}$.

\section{Bare versus BO Phonon-Phonon Coupling}
\label{bareBOsec}

Before developing a many-body perturbation theory with harmonic and anharmonic 
vertices, it is useful to  establish the relation between the 
bare quantities $K^{0}$ and $\Q^{0}$ appearing in the {\em ab initio} 
Hamiltonian and the BO 
quantities $K^{BO}$ and $\Q^{BO}$ appearing in the textbook Hamiltonian. This will be  
essential to recognize the occurrence of multiple counting in the 
textbook formulation.

The BO energy is the lowest energy eigenvalue of the BO Hamiltonian 
\begin{align}
\hat{H}_{BO}(\blR)| \psi_{BO}(\blR)\rangle
=E_{BO}(\blR)| \psi_{BO}(\blR)\rangle,
\end{align}
where $\hat{H}_{BO}(\blR)=\lim_{M_{i}\to\iif}\hat{H}$ is the infinite 
nuclear mass limit of the full Hamiltonian in Eq.~(\ref{elnufull}) 
evaluated at the classical nuclear coordinates, i.e., $\hat{\blR}\to 
\blR$. According to the Hellmann–Feynman theorem 
\begin{align}
	 \frac{\partial E_{BO}(\blR)}{\partial R_{i\alpha}} &= \langle \psi_{BO}(\blR)| \frac{\partial \hat{H}_{BO}(\blR)}{\partial R_{i\alpha}}| \psi_{BO}(\blR)\rangle
	 \nn\\
	 &=\frac{\partial E_{n-n}(\blR)}{\partial R_{i\alpha}}+ \int 
	 d\blx \ \frac{\partial V(\blr,\blR)}{\partial R_{i\alpha}} 
	 n_{BO}(\blx,\blR),
\end{align}
where  $n_{BO}(\blx,\blR)\equiv\langle \psi_{BO}(\blR)| \hat{n}(\blx)| 
\psi_{BO}(\blR)\rangle$. A second differentiation 
yields
\begin{align}
	\frac{\partial^2 E_{BO}(\blR)}{\partial R_{i\alpha} \partial 
	R_{j\beta}}&=
	\frac{\partial^2 E_{n-n}(\blR)}{\partial R_{i\alpha} 
\partial R_{j\beta}} 
+ \int d\blx \, \frac{\partial^2 V(\blr, \blR)}{\partial R_{i\alpha} \partial 
	R_{j\beta}} n_{BO}(\blx,\blR) 
	\nn\\
	&+\int d\blx \frac{\partial V(\blr, \blR)}{\partial R_{i\alpha}} 
	\frac{\partial n_{BO}(\blx,\blR)}{\partial R_{j\beta}}.
\label{2ndder}
\end{align}
Evaluating this result in $\blR=\blR^{0}$, and taking into account the definitions 
of $K{^{BO}}$ in Eq.~(\ref{bodm}), $g$ and $g^{DW}$ in 
Eqs.~(\ref{bareg}) and (\ref{baregdw}), and $K^{0}$ in Eq.~(\ref{0dm}) we 
obtain~\cite{stefanucci_in-and-out_2023,stefanucci_first-principles_2025}
\begin{align}
K^{BO}_{i\alpha j \beta }&=K^{0}_{i\alpha j \beta }+
\int d\blx g_{i\a}(\blr)
	\frac{\partial n_{BO}(\blx,\blR)}{\partial 
	R_{j\beta}}\bigg|_{\blR^{0}}
	\nn\\&+
\int d\blx \, g^{DW}_{i\alpha j\beta}(\blr) 
[n^{0}_{BO}(\blx)-n^{0}(\blx)] 
\label{kbok0}
\end{align}
where $n^{0}_{BO}(\blx)\equiv n_{BO}(\blx,\blR^{0})$. The second line 
in this equation is negligible whenever nuclear quantum 
fluctuations have negligible impact on the equilibrium electronic density, a 
condition implicitly assumed in all approaches based on Density 
Functional Theory.

Further differentiating Eq.~(\ref{2ndder}), evaluating the result in 
$\blR=\blR^{0}$ and taking into account the definition of $\Q^{BO}$ in 
Eq.~(\ref{bophph}) and $\Q^{0}$ in Eq.~(\ref{0phph}) we find
\begin{align}
&\Psi^{BO}_{i\alpha j \beta k\gamma} 
=\Psi^0_{i\alpha j \beta k\gamma}+\int d\blx \ 
g_{i\alpha}(\blr) \frac{\partial^2 
n_{BO}(\blx,\blR)}{\partial R_{j\beta} \partial 
R_{k\gamma}}\bigg |_{\blR^{0}} 
 \nn\\ &+ \int d\blx \ \Big[g_{i\alpha k\gamma}^{DW}(\blr)
\frac{\partial n_{BO}(\blx,\blR)}{\partial R_{j\beta}}\bigg 
|_{\blR^{0}}+ g_{i\alpha j 
\beta}^{DW}(\blr) 
\ \frac{\partial n_{BO}(\blx,\blR)}{\partial R_{k 
\gamma}}\bigg |_{\blR^{0}}   \Big]  
\nn\\
&+ \int d\blx \, g^{(3)}_{i\alpha j\beta k\gamma}(\blr)
[n^{0}_{BO}(\blx)-n^{0}(\blx)]\nuovo{.}
\label{qboq0}
\end{align}
In the following we do not discuss further the terms proportional to 
$n^{0}_{BO}(\blx)-n^{0}(\blx)$, which we assume to be vanishingly 
small. If this difference is 
sizable, then BO quantities like $K{^{BO}}$ and $\Q{^{BO}}$ 
lose their physical significance. Moreover, in this case the {\em 
ab initio} Hamiltonian should be regarded as a functional 
of the equilibrium density $n^{0}$, as discussed in detail in 
Ref.~\cite{stefanucci_in-and-out_2023}.

\subsection{Connection through Response Functions}

The derivatives of the BO density in Eqs.~(\ref{kbok0}) and (\ref{qboq0})
can be calculated using  
linear and quadratic response theory. Writing $\blR=\blR^{0}+\d \blR$ we have
\begin{widetext}
\allowdisplaybreaks
\begin{align}
n_{BO}(\blx,\blR)&=n^{0}_{BO}(\blx)+  \int dt_1 
d\blx_1 
\chi^R_{\rm clamp}(\blx,t;\blx_1,t_1)
\Big[\sum_{i\alpha} g_{i\alpha}(\blr_{1})\delta R_{i\alpha} 
+\frac{1}{2} \sum_{i\alpha j \beta} g_{i\alpha j \beta}^{DW}(\blr_1) \delta R_{i\alpha} \delta 
R_{j\beta}\Big]\nn  \\* & +\int dt_1 
d\blx_1 dt_2 d\blx_2 \ 
\chi^{(2)R}_{\rm clamp}(\blx,t;\blx_1,t_1;\blx_2,t_2)
\sum_{i\alpha j\beta }
g_{i\alpha}(\blr_1) \delta R_{i\alpha}g_{j\beta}^{}(\blr_2)   
 \delta R_{j\beta}     
\end{align}
where ${\chi^R_{\rm clamp}}$ and ${\chi^{(2)R}_{\rm clamp}}$ are the retarded components of the linear and quadratic response 
functions at clamped nuclei~\cite{dalgaard_quadratic_1982,olsen_linear_1985,sengelov_direct_1988,dar_curing_2023}:
\begin{align}
\chi^R_{\rm clamp}(\blx_{1},t_{1};\blx_2,t_2)&=-i \theta(t_{1}-t_2)  \bra[ 
\hat{n}_H(\blx_{1},t_{1}),\hat{n}_H(\blx_2,t_2)]\ket_{\rm clamp}  , 
\label{ChiRfirstdef}
\\
\chi^{(2)R}_{\rm clamp}(\blx_{1},t_{1};\blx_2,t_2;\blx_3,t_3)&= 
-\frac{1}{2}\theta(t_{1}-t_2)\theta(t_2-t_3)  
\bra[[\hat{n}_H(\blx_{1},t_{1}), 
\hat{n}_{H}(\blx_2,t_2)],\hat{n}_{H}(\blx_3,t_3)]\ket_{\rm clamp}
\nn
\\* &-\frac{1}{2} \theta(t_{1}-t_3)\theta(t_3-t_2) \bra 
[ [ \hat{n}_H(\blx_{1},t_{1}), 
\hat{n}_{H}(\blx_3,t_3)],\hat{n}_{H}(\blx_2,t_2)  
]\ket_{\rm clamp} .
\label{OmegaRfirstdef}        
\end{align}
The average $\bra \ldots\ket_{\rm clamp}$ signifies that 
${\hat{n}_{H}}$ is the density operator in the Heisenberg picture with 
respect to the BO Hamiltonian $\hat{H}_{BO}(\blR^{0})$.
The response functions depend only on the time differences and can be Fourier 
transformed according to
\begin{align}
\chi^R_{\rm clamp}(\blx_{1},\blx_2;\omega) &= \int dt_{2} \ e^{{+}i\omega 
(t_{1}-t_{2})} \chi^R_{\rm clamp}(\blx_{1},t_{1};\blx_2,t_2),   
\\
\chi^{(2)R}_{\rm clamp}(\blx_{1},\blx_2,\blx_3;\omega_1,\omega_2)&= \int 
d t_2 d t_3 \ e^{{+}i[\omega_1 (t_{1}-t_{2})+ \omega_2 (t_{1}-t_{3})]} 
\chi^{(2)R}_{\rm clamp}(\blx_{1},t_{1};\blx_2,t_2;\blx_3,t_3).
\end{align}
Therefore, we can connect the BO dynamical matrix and ph-ph coupling 
 to the corresponding bare quantities through 
the response functions at zero frequency. Taking into account Eqs.~(\ref{kbok0}) and 
(\ref{qboq0}) we find
\begin{align}
K^{BO}_{i\alpha j \beta}&=K^0_{i\alpha j \beta}+ \int d\blx_{1}  
d\blx_2 g_{i\alpha}(\blr_{1})g_{j \beta}(\blr_2) \chi^R_{\rm 
clamp}(\blx_{1},\blx_2;0) ,
\label{kk0rel}         
\\
\Psi^{BO}_{i\alpha j \beta k\gamma}&=\Psi_{i\alpha j \beta k\gamma}^{0}+ 2 
\int d\blx_{1} d\blx_2 d\blx_3  
g_{i\alpha}(\blr_{1})g_{j\beta}(\blr_2)g_{k\gamma}(\blr_3) 
\chi^{(2)R}_{\rm clamp}(\blx_{1},\blx_2,\blx_3;0,0) \nn \\* & +\int d\blx_{1} 
d\blx_2 \bigg ( g_{i\alpha j 
\beta}^{DW}(\blr_{1})g_{k\gamma}(\blr_2)+g_{i\alpha k 
\gamma}^{DW}(\blr_{1})g_{j\beta}(\blr_2)+ g_{j \beta 
k\gamma}^{DW}(\blr_{1})g_{i\alpha}(\blr_2)\bigg)\chi_{\rm 
clamp}^R(\blx_{1},\blx_2;0) .
\label{relationpsiekanspanreal}         
\end{align}
\end{widetext}

By construction, the BO and bare dynamical matrices, as well as the 
ph-ph couplings, are totally symmetric. This property is preserved by the 
relations above, since the zero-frequency response functions are 
invariant under arbitrary permutations of the coordinates.

\subsection{Response Functions and Green's Functions}

Retarded response functions are not the primary quantities in terms 
of which many-body perturbation theory (MBPT) is formulated. Instead, 
the formalism uses contour-ordered correlators, 
which, for systems in equilibrium at zero temperature, reduce 
to time-ordered correlators.   
Establishing the relationship between retarded and contour-ordered 
correlators allows us to identify the emergence of BO 
quantities in the MBPT treatment of the {\em ab initio} Hamiltonian, 
see Section~\ref{secDC}.  

The contour-ordered linear response function is defined 
as~\cite{svl-book_2025}
\begin{align}
	\chi(1;2)=\chi(\blx_1,z_1;\blx_2,z_2)=-i \langle \mathcal{T} 
	\big\{ \Delta\hat{n}_H(\blx_1,z_1)\Delta\hat{n}_H(\blx_2,z_2) 
	\big\}\rangle \label{defchi} ,
\end{align}
where we use the 
short-hand notation $1=(\blx_{1},z_{1})$, $2=(\blx_{2},z_{2})$, etc., to denote 
the position-spin coordinates and the {times $z$ on the Keldysh contour}. To zeroth 
order, Wick's theorem yields 
\begin{align}\chi(1;2)=-i 
	G(1;2)G(2;1)=\raisebox{-4.7mm}{\includegraphics[scale=0.385]{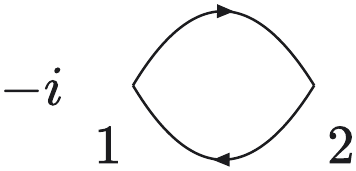}},
\label{0thchi}
\end{align}	 
with $G$ the one-electron 
Green's function. Similarly, the contour-ordered 
quadratic response function is defined as
\begin{align}
	\chi^{(2)}(1;2;3)&=\chi^{(2)}(\blx_1 ,z_1;\blx_2, z_2; \blx_3, z_3 )  
	\nn\\&= 
	-\frac{1}{2} \langle{\mathcal{T}\big\{ \Delta 
	\hat{n}_H(\blx_1,z_1) \Delta \hat{n}_H(\blx_2,z_2)\Delta 
	\hat{n}_H(\blx_3,z_3 ) \big\}} \rangle ,
	\label{defOmegasucon}     
\end{align}
and its zeroth-order expression in terms of Green's functions reads
\begin{align}
\chi^{(2)}(1;2;3)&=-\frac{i}{2} \bigg(G(1;2)G(2;3)G(3;1)
\nn\\&+G(1;3)G(3;2)G(2;1)\bigg)
\nn\\&=\raisebox{-6.1mm}{\includegraphics[scale=0.385]{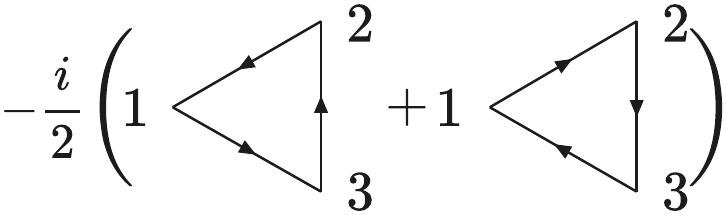}}.
\label{0thchi2}
\end{align}

For contour times $z$ on the forward ($z=t_{-}$) or backward 
($z=t_{+}$) branch we define $1_{{\xi}}=\blx_{1}t_{1{\xi}}$, 
$2_{{\xi}}=\blx_{2}t_{2{\xi}}$, etc., where ${\xi}=\pm$. The linear response 
function on the contour is then equivalent to $2^{2}$ real-time 
functions
\begin{align}
\chi_{{\xi}_{1}{\xi}_{2}}(\blx_{1},t_{1};\blx_2,t_2)=
\chi(1_{{\xi}_{1}};2_{{\xi}_{2}}).
\end{align}
It is common to refer to $\chi_{+-}$ as the greater component and to 
$\chi_{-+}$ as the lesser component.
Similarly, the quadratic response 
function on the contour is equivalent to $2^{3}$ real-time 
functions
\begin{align}
\chi^{(2)}_{{\xi}_{1}{\xi}_{2}{\xi}_{3}}(\blx_{1},t_{1};\blx_2,t_2;\blx_3,t_3)=
\chi^{(2)}(1_{{\xi}_{1}};2_{{\xi}_{2}};3_{{\xi}_{3}}).
\end{align}

The retarded response function 
$\chi^{R}(\blx_{1},t_{1};\blx_2,t_2)$ is built from these real-time 
functions according to
\begin{align}
\chi^{R}=\th(t_{1}-t_{2})
\big[\chi_{+-}-\chi_{-+}\big].
\label{chiR}
\end{align}
Similarly, for the retarded response function 
$\chi^{(2)R}(\blx_{1},t_{1};\blx_2,t_2;\blx_3,t_3)$ we 
have~\cite{danielewicz_quantum_1984,hyrkas_contour_2019}
\begin{align}
\chi^{(2)R} & = \theta(t_1,t_2,t_3) \big[ \chi^{(2)}_{+--} + 
\chi^{(2)}_{-++} - \chi^{(2)}_{++-} - \chi^{(2)}_{--+} \big]
\nn\\&+  
\theta(t_1,t_3,t_2) \big[ \chi^{(2)}_{+--} + \chi^{(2)}_{-++} - 
\chi^{(2)}_{+-+} - \chi^{(2)}_{-+-} \big] ,
\label{defretarded123}      
\end{align}
where $\theta(t_1,t_2,t_3)=\theta(t_1-t_2) \theta(t_2-t_3)$.
The response functions in Eqs.~(\ref{ChiRfirstdef}) and 
(\ref{OmegaRfirstdef}) correspond to {evaluating} Eqs.~(\ref{chiR}) and 
(\ref{defretarded123}) at clamped nuclei.

\section{Multiple Countings in the Textbook Formulation}
\label{secDC}

The textbook and {\em ab initio} Hamiltonians differ in two key 
aspects. 
First, in $\hat{H}_{\rm txb}$ the terms coupling electrons to phonons 
do not have their “uncorrelated” contributions subtracted, whereas 
this subtraction is built into $\hat{H}_{\rm ai}$. For instance, the 
e–ph coupling term $g\hat{U}\hat{n}$ in $\hat{H}_{\rm txb}$ 
is replaced by $g\hat{U}(\hat{n}-\langle \hat{n} \rangle)$ in 
$\hat{H}_{\rm ai}$.       
Subtraction of the uncorrelated part leads to an exact 
cancellation of tadpole-like diagrams, thereby ensuring a vanishing 
net force on the nuclei in equilibrium. This zero-force theorem is 
not satisfied by $\hat{H}_{\rm txb}$, see Eq.~(\ref{eomP}).
The second crucial difference is the presence of dressed BO 
quantities, such as $K{^{BO}}$ and $\Q{^{BO}}$, in place of their bare counterparts.
This implies that the noninteracting phonon propagator and the ph-ph interaction 
vertex differ between the two formulations, even though the topology 
of the corresponding diagrammatic expansions is identical.  
Let us expand on the implications of this aspect.

\subsection{Double Counting from Harmonic Vertices}

In the harmonic theory, the only e–ph 
coupling is $g$, which is 
identical in the textbook and {\em ab initio} formulations. 
Consequently, the phonon self-energy,
\begin{align}
\P_{i\a j\b}(z_{1},z_{2})=\int d\blx_{1}d\blx_{2}
g_{i\a}(\blr_{1})\tilde{\chi}(1;2)g_{j\b}(\blr_{2}),
\label{harmse}
\end{align}
is the same in both cases. As pointed out in 
Ref.~\cite{stefanucci_exact_2025}, $\tilde{\chi}$ in 
Eq.~(\ref{harmse}) is the
phonon-irreducible density response function. The relation between 
the full density response function $\chi$ and $\tilde{\chi}$ is 
$\chi=\tilde{\chi}+\tilde{\chi}gD^{0}g\chi$, where $D^{0}$ is the 
bare phononic Green's function. The diagrams for 
$\tilde{\chi}$ {contain} both Coulomb interaction vertices $v$ and e-ph 
vertices $g$. The response function at clamped nuclei corresponds to 
{evaluating} $\tilde{\chi}$ at $g=0$. Therefore
\begin{align}
\chi_{\rm clamp}=\tilde{\chi}|_{g=0}=\chi|_{g=0}.
\label{chiclampchitilde}
\end{align}
	
Although the phononic self-energy is the same in both formulations, 
the interacting phononic Green’s functions $D$ differ, 
since they are built on different reference systems. In particular, the retarded component of the textbook formulation reads 
(in matrix form)    
\begin{align}
D^{R}_{\rm txb}(\w)=[(\w+i\eta)^{2}M-K^{BO}-\P^{R}(\w)]{^{-1}},
\label{stdD}
\end{align}
with $M_{i\a j\b}=\d_{ij}\d_{\a\b}M_{i}$, 
whereas in the {\em ab initio} formulation it reads
\begin{align}
D^{R}_{\rm ai}(\w)=[(\w+i\eta)^{2}M-K^{0}-\P^{R}(\w)]{^{-1}}.
\label{aiD}
\end{align}
The retarded component of the self-energy is usually separated into a 
frequency-independent Drude-like contribution and a dynamical contribution, 
\begin{align}
\P^{R}(\w)=\P^{\rm Drude}+\D\P^{R}(\w),
\end{align}
with
\begin{align}
\P^{\rm Drude}_{i\a j\b}&=
\int d\blx_{1}d\blx_{2}
g_{i\a}(\blr_{1})\tilde{\chi}^{R}(\blx_{1},\blx_{2};0)g_{j\b}(\blr_{2}).
\end{align}
At clamped nuclei, i.e., upon approximating $\tilde{\chi}\mathrel{\nuovo{=}} 
\chi_{\rm clamp}$, the Drude contribution equals the difference 
between $K^{BO}$ and $K^{0}$, see Eq.~(\ref{kk0rel}). It follows that the 
denominator in Eq.~(\ref{stdD}) contains   $K^{BO}+\P^{\rm Drude}=
K^{0}+2\P^{\rm Drude}$, clearly exposing a double-counting problem. 
By contrast, the denominator in Eq.~(\ref{aiD}) contains
$K^{0}+\P^{\rm Drude}=K^{BO}$, and hence
the physical BO frequencies. The take-home message is that, when using 
$\hat{H}_{\rm txb}$ in MBPT, the Drude contribution must be subtracted 
from the phononic self-energy by hand. Conversely, including the 
phonon-frequency renormalization would amount to double counting a 
contribution that is already accounted for.

\subsection{Multiple Counting from Anharmonic Vertices}

\begin{figure*}[tbp]
    \centering
\includegraphics[scale=0.385]{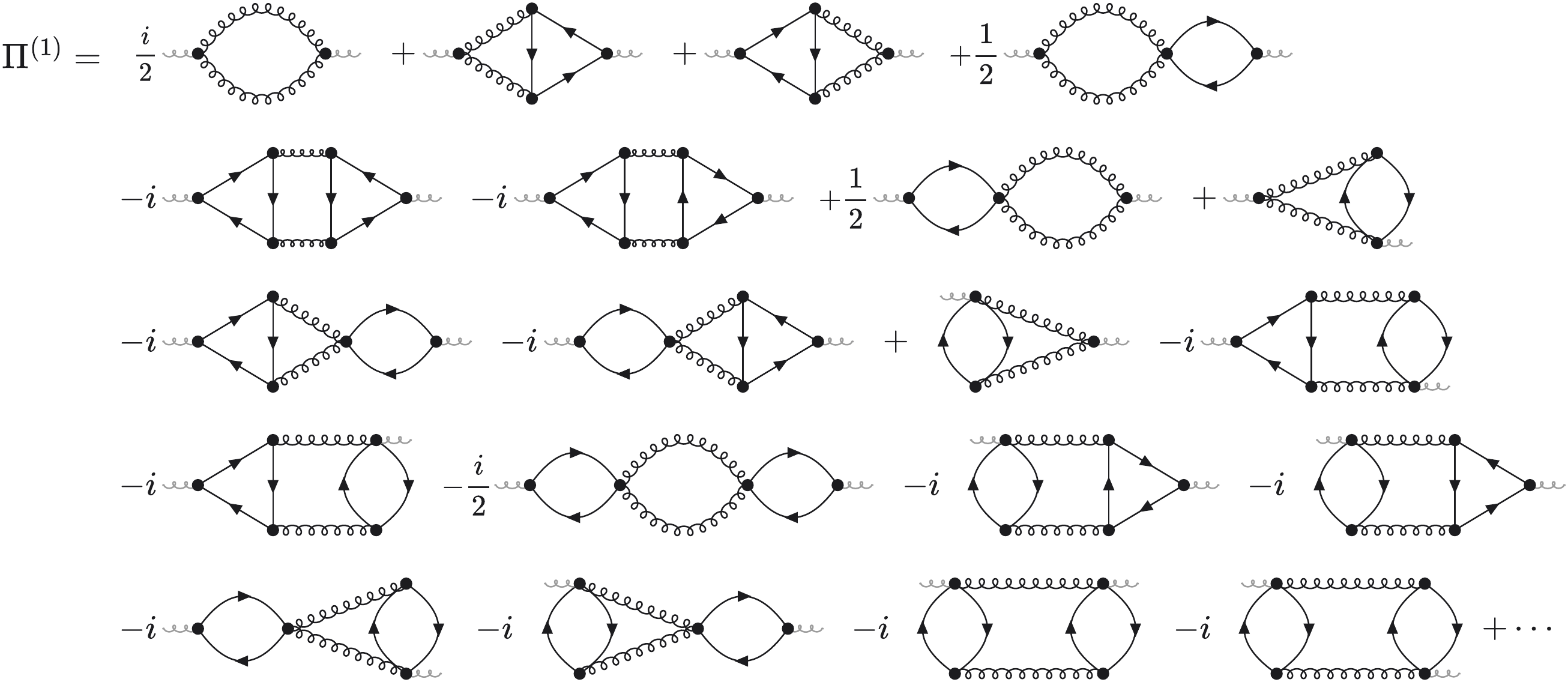}
\caption{Phononic self-energy diagrams of the class $\P^{(1)}$, i.e., two-$D$-reducible 
diagrams, with at most two $D$-lines, at zeroth order in the Coulomb interaction. 
The dots denote diagrams with more than two $D$-lines. All diagrams 
in this work were generated using the code FeynmanStudio~\cite{FeynmanStudio}.  }
\label{2DredPi}
\end{figure*}

The inclusion of cubic anharmonicity introduces an additional,
conceptually distinct, multiple-counting issue when MBPT is applied to 
the textbook Hamiltonian. 
In Fig.~\ref{2DredPi}, we show all (twenty) self-energy diagrams which are of 
zeroth order in the Coulomb interaction $v$,  contain at most two 
$D$-lines and are two-$D$-reducible.
Alongside solid lines for electronic Green's 
functions $G$, we use springs for the phononic Green's function $D$, 
and 
\begin{align}
\raisebox{-3.1mm}{\includegraphics[scale=0.385]{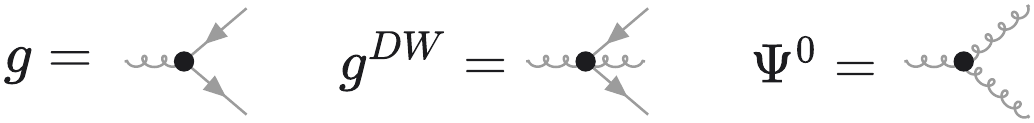}}
\end{align}
for the e-ph, Debye--Waller and ph-ph couplings, see 
Eqs.~(\ref{bareg}), (\ref{baregdw}) and (\ref{0phph}).    
Faded lines are used to 
indicate the lines to be attached to the vertices.
For simplicity, all prefactors are written explicitly in front of the 
diagrams, making their translation into mathematical expressions 
straightforward.    

We can rewrite the twenty diagrams of 
Fig.~\ref{2DredPi} in an extremely compact form 
by introducing the three-point vertex
\begin{align}
&\Psi^{\rm clamp}_{i\alpha j \beta k\gamma}(z_{1},z_{2},z_{3})\equiv 
\d(z_{1},z_{2})\d(z_{2},z_{3})\Psi_{i\alpha j \beta k\gamma}^{0}
\nn\\
&\enspace+ 2
\int d\blx_{1} d\blx_2 d\blx_3  
g_{i\alpha}(\blr_{1})g_{j\beta}(\blr_2)g_{k\gamma}(\blr_3) 
\chi^{(2)}_{\rm clamp}(1;2;3)  \nn \\ 
 &\enspace+\d(z_{1},z_{2})\int d\blx_{1} 
d\blx_2 g_{i\alpha j 
\beta}^{DW}(\blr_{1})g_{k\gamma}(\blr_2)\chi_{\rm clamp}(\blx_{1},z_{2};\blx_2,z_{3})
\nn\\
&\enspace+\d(z_{3},z_{1})\int d\blx_{1} 
d\blx_2 g_{i\alpha k 
\gamma}^{DW}(\blr_{1})g_{j\beta}(\blr_2)\chi_{\rm clamp}(\blx_{1},z_{1};\blx_2,z_{2})
\nn\\
&\enspace+\d(z_{2},z_{3})\int d\blx_{1} 
d\blx_2 g_{j \beta 
k\gamma}^{DW}(\blr_{1})g_{i\alpha}(\blr_2)
\chi_{\rm clamp}(\blx_1,z_{3};\blx_{2},z_{1}).
\label{3pointv}
\end{align}
At $v=0$ the clamped response functions reduce to Eqs.~(\ref{0thchi}) and (\ref{0thchi2}), 
and the three-point vertex simplifies to
\begin{align}
\raisebox{-13.9mm}{\includegraphics[scale=0.385]{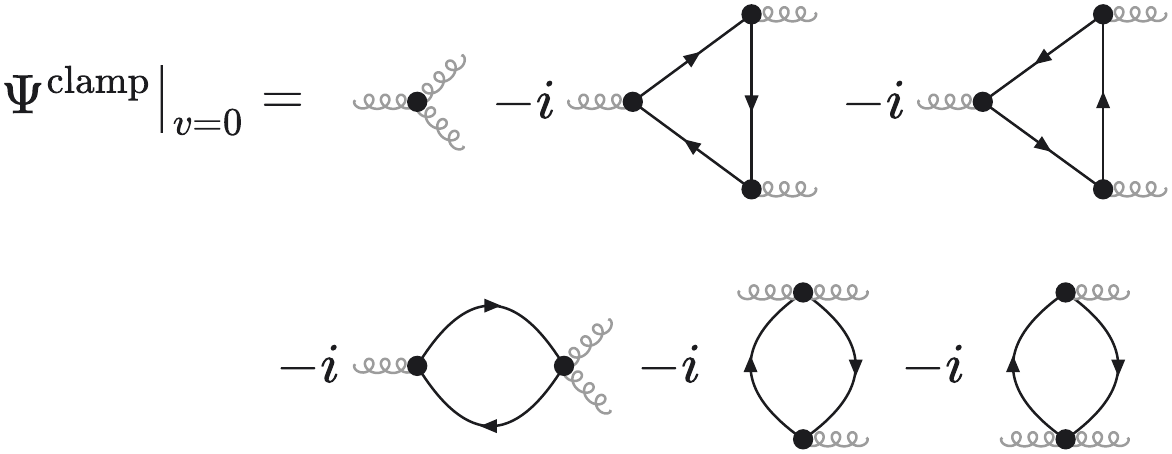}}
\label{psiclampdiag}
\end{align}
We thus see that the contribution to the phonon self-energy
\begin{align}
\Pi^{\rm ph-ph}_{i\a i'\a'}(z,z')&=\frac{i}{2}\sum_{j\b k\g}\sum_{j'\b'k'\g'}
\int dz_{1}dz_{2}dz_{1}'dz_{2}'
\nn\\
&\times\Psi^{\rm clamp}_{i\alpha j \beta k\gamma}(z,z_{1},z_{2})
D_{j\b j'\b'}(z_{1},z_{1}')
\nn\\
&\times D_{k\g k'\g'}(z_{2},z_{2}')
\Psi^{\rm clamp}_{i'\alpha' j' \beta' k'\gamma'}(z',z'_{1},z'_{2}).
\label{anhsigma}
\end{align}
contains the twenty diagrams of Fig.~\ref{2DredPi} plus  
two-$D$-reducible diagrams of higher order in the Coulomb interaction.

Interestingly,  the ``chest expander'' diagrams of order $g^{6}$ 
(first two diagrams in the second row of Fig.~\ref{2DredPi})
have been previously analyzed by Varma and 
Simons~\cite{varma_strong-coupling_1983}, who referred to them as ``cubic 
anharmonic self-energy diagrams''.
Within our classification, however, these contributions are more 
appropriately regarded as higher-order diagrams of the harmonic 
theory.   In fact, the ``chest expander'' diagrams 
have the structure of Eq.~(\ref{harmse}), which is the exact 
self-energy of the harmonic {\em ab initio} theory.

Further physical insight into the self-energy of 
Eq.~(\ref{anhsigma}) can be gained by implementing a static (i.e., 
time-local) approximation for the three-point vertex. This amounts to 
retaining only the Drude contribution in $\chi_{\rm clamp}$, i.e.,
\begin{align}
\chi_{\rm clamp}(1;2)\approx 
\d(z_{1},z_{2})\chi^{R}_{{\rm clamp}}(\blx_{1},\blx_{2};0),
\label{staticchi}
\end{align}
and to approximating the quadratic response function as
\begin{align}
\chi^{(2)}_{\rm clamp}(1;2;3)\approx \d(z_{1},z_{2})\d(z_{2},z_{3})
\chi^{(2)R}_{{\rm clamp}}(\blx_{1},\blx_{2},\blx_{3};0,0).
\label{staticchi2}
\end{align}
Inserting Eqs.~(\ref{staticchi}) and (\ref{staticchi2}) into 
Eq.~(\ref{3pointv}), 
we obtain the static approximation to the 
three-point vertex: $\Q^{\rm clamp}\approx  \Q^{\rm clamp+stat}$.
Comparing $\Psi^{\rm clamp+stat}$ with 
Eq.~(\ref{relationpsiekanspanreal}), we 
 infer that
\begin{align}
\Psi^{\rm clamp+stat}_{i\alpha j \beta k\gamma}(z_{1},z_{2},z_{3})=
\d(z_{1},z_{2})\d(z_{2},z_{3})\Psi^{BO}_{i\alpha j \beta k\gamma}.
\label{psistatBO}
\end{align}
Thus, the BO ph-ph coupling emerges naturally from the {\em ab initio} 
MBPT formulation at higher order in  $g$ and $g^{DW}$. In 
particular, evaluating Eq.~(\ref{anhsigma}) using the static 
approximation Eq.~(\ref{psistatBO}) for the three-point vertex we get
\begin{align}
\Pi^{\rm ph-ph}_{i\a i'\a'}(z,z')&\approx \frac{i}{2}\sum_{j\b k\g}\sum_{j'\b'k'\g'}
\Psi^{BO}_{i\alpha j \beta k\gamma}
D_{j\b j'\b'}(z,z')
\nn\\
&\times D_{k\g k'\g'}({z,z'})
\Psi^{BO}_{i'\alpha' j' \beta' k'\gamma'}.
\label{anhsigmastat}
\end{align}

Let us now consider the textbook Hamiltonian. The diagrams of 
Fig.~\ref{2DredPi} are common to both 
the textbook and the {\em ab initio} formulations; 
the only difference being the ph-ph vertex, which is 
given by $\Q^{BO}$ and $\Q^{0}$, respectively. 
In the textbook formulation, 
the first diagram of Fig.~\ref{2DredPi} coincides 
precisely with the right hand side of Eq.~(\ref{anhsigmastat}).
 However, $\hat{H}_{\rm txb}$ 
also contains the e-ph couplings $g$ and $g^{DW}$, and therefore its 
perturbative expansion 
generates the remaining 19 diagrams of Fig.~\ref{2DredPi} as well. 
As we have just 
shown, in the {\em ab initio} theory these are the diagrams that  
build $\Q^{BO}$ out of $\Q^{0}$. Consequently, in the textbook formulation these
19 diagrams are counted multiple times. For instance, the 
``chest-expander'' diagrams appear explicitly in the perturbative 
expansion, but are also implicitly included in the first, second, and 
third diagrams of Fig.~\ref{2DredPi}.

We conclude that  $\hat{H}_{\rm {txb}}$ 
is not suited for perturbative treatments beyond the leading order, 
and, even at leading order, can at best
reproduce the static approximation of the {\em ab initio} theory.

\section{The Exact Phonon Self-Energy}
\label{secexact}

We use the {\em ab initio} Hamiltonian in Eq.~(\ref{HEN3})
to resum the diagrammatic expansion of the phononic
self-energy in terms of renormalized vertices.
To ease the presentation, we initially neglect diagrams with
Coulomb interaction vertices.

We begin by noting that the equilibrium $\Pi$ contains
no diagrams from which a vacuum diagram can be carved out by cutting
a single $D$-line, owing to the subtraction of the
averages $n^{0}=\bra \hat{n}\ket_{0}$, $\langle \hat{U}\Delta
\hat{n} \rangle_{0}$ and $\langle \hat{U}\hat{U} \rangle_{0}$ in
$\hat{H}_{\rm ai}$. Moreover, diagrams with electronic or phononic self-energy
insertions must be excluded since $G$ and $D$ are already dressed.

\subsection{Three Classes of Diagrams}
\label{3classsec}

\begin{figure*}[!t]
    \centering
\includegraphics[scale=0.385]{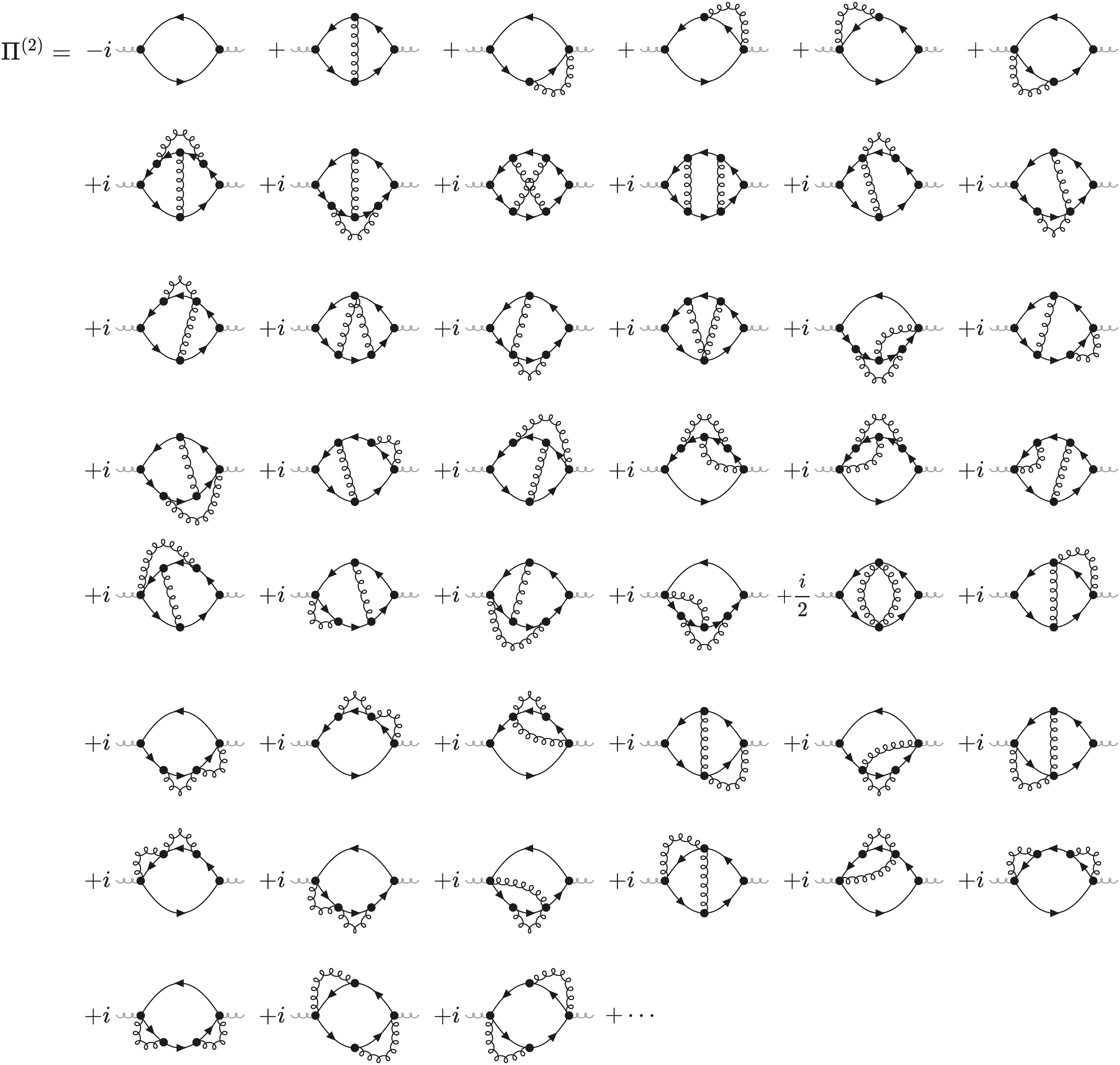}

\vspace{0.5cm}
\includegraphics[scale=0.385]{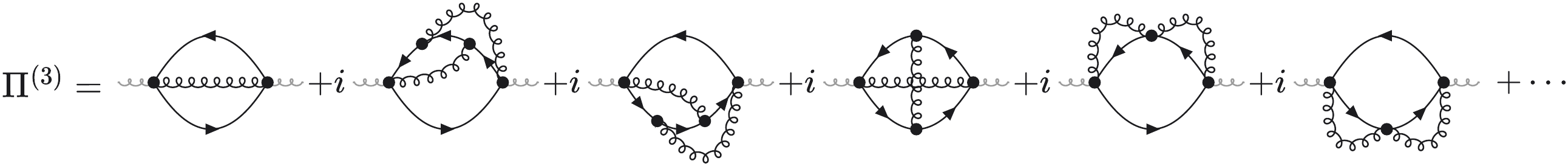}
\caption{Example diagrams of the class $\P^{(2)}$ (top) and 
$\P^{(3)}$ (bottom). The figure shows all diagrams that are of 
zeroth order in the Coulomb interaction $v$ and contain 
at most two $D$-lines.}
\label{Pi2-3fig}
\end{figure*}

We group the self-energy diagrams into three classes:
\begin{itemize}[leftmargin=*]
\item $\P^{(1)}$: the two-$D$-reducible diagrams;
\item $\P^{(2)}$: the two-$D$-irreducible and two-$G$-reducible diagrams;
\item $\P^{(3)}$: the two-$D$-irreducible and two-$G$-irreducible diagrams.
\end{itemize}
Example diagrams of $\P^{(1)}$ with at most two $D$-lines are those of 
Fig.~\ref{2DredPi}, whereas example diagrams of $\P^{(2)}$ and $\P^{(3)}$ with at 
most two $D$-lines are shown in Fig.~\ref{Pi2-3fig}.
The three classes are disjoint: $\P^{(2)}$ and $\P^{(3)}$ contain only 
two-$D$-irreducible diagrams, and hence have no diagram in common with 
$\P^{(1)}$; $\P^{(2)}$ contains only two-$G$-reducible diagrams and 
$\P^{(3)}$ only two-$G$-irreducible diagrams, and hence they have no diagram 
in common either. Thus, the exact self-energy of the 
anharmonic theory can be decomposed as
\begin{align}
\P=\P^{(1)}+\P^{(2)}+\P^{(3)}.
\label{pidecomp}
\end{align}

We observe that the harmonic self-energy in Eq.~(\ref{harmse}) 
corresponds to retaining diagrams with only $g$ and $v$ vertices. 
According to the above classification, such diagrams are 
included in $\P^{(1)}$ (e.g., the ``chest-expander'' diagrams) and  
$\Pi^{(2)}$. No harmonic diagrams occur in $\P^{(3)}$, since all its 
contributions are at least quadratic in $g^{DW}$.
The first diagram of $\P^{(2)}$ in Fig.~\ref{Pi2-3fig} is 
of order $g^{2}$, and corresponds
to the lowest-order self-energy diagram of the harmonic theory.
We then find
one diagram of order $g^{4}$ (second diagram) and four 
diagrams of order $g^{6}$   
(first four diagrams in the second row). All other diagrams 
feature at least one $g^{DW}$ vertex. The diagram of order $g^{4}$, together
with the diagrams
$\raisebox{-2.5mm}{\includegraphics[scale=0.172]{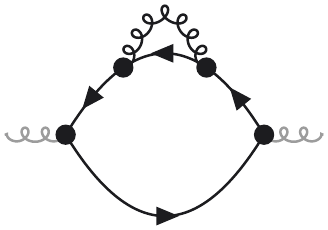}}$ and 
$\raisebox{-2.5mm}{\includegraphics[scale=0.172]{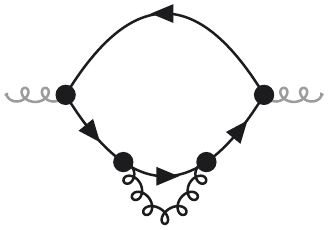}}$
(same order in $g$ but with Fan–Migdal self-energy insertions and
therefore excluded here), have
been interpreted as electron-mediated quartic anharmonic
contributions~\cite{varma_strong-coupling_1983,yoshiyama_effects_1986,novko_electron-mediated_2018,girotto_electron-mediated_2025}.
However, they in fact emerge from the many-body diagrammatic 
expansion of the harmonic {\em ab initio} Hamiltonian.

\subsection{Irreducible Vertices}

The self-energies $\P^{(1)}$, $\P^{(2)}$ and $\P^{(3)}$
can be written in a compact form in terms of suitable irreducible vertices,
which we now introduce. The first irreducible vertex $\Q^{\rm irr}$ is constructed from the 
diagrams of $\P^{(1)}$ by cutting two $D$-lines, thereby
producing a two-$D$-irreducible structure. Equivalently, $\Q^{\rm irr}$ 
is the sum of all 
two-$D$-irreducible vertices with three external phonon lines:
\begin{align}
\raisebox{-23.4mm}{\includegraphics[scale=0.385]{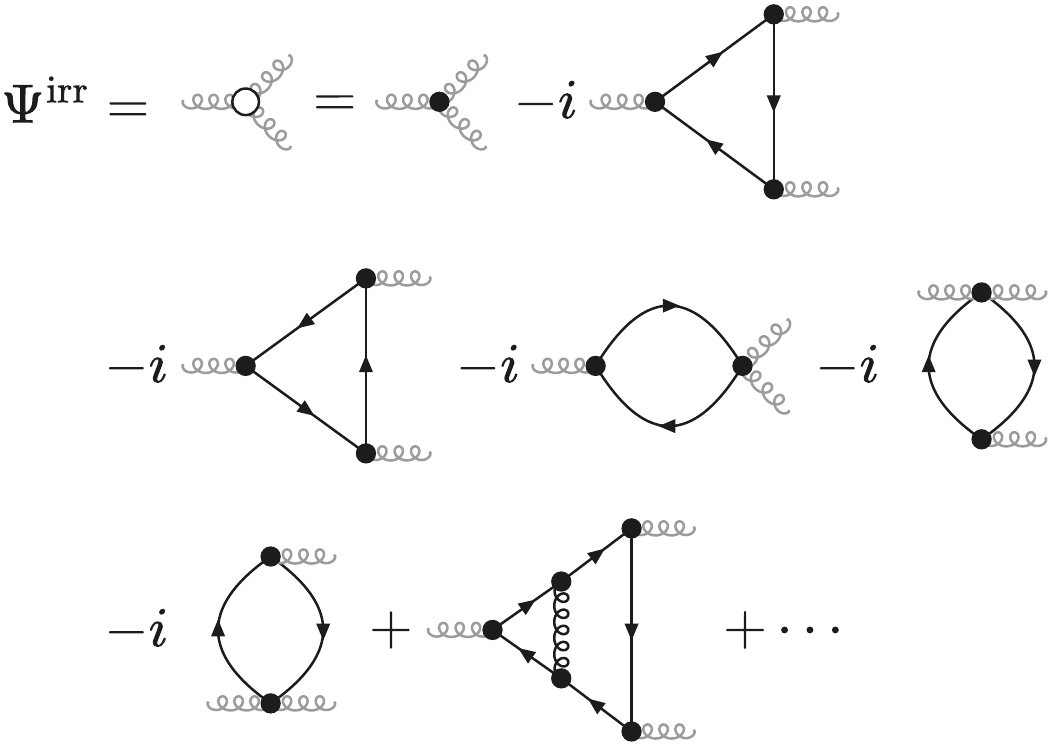}}
\label{psi-irr}
\end{align}

The irreducible vertex $\Q^{\rm irr}$ reduces to $\Q^{\rm clamp}$ in 
Eq.~(\ref{3pointv}) upon discarding all
diagrams containing internal $D$-lines, 
such as the last diagram in Eq.~(\ref{psi-irr}).
Since $\Q^{\rm clamp}$ reduces to
$\Q^{BO}$  in the static approximation [see Eq.~(\ref{psistatBO})], 
the static approximation to $\Q^{\rm irr}$ 
provides an improved three-phonon scattering amplitude. 
As already discussed in the last 
paragraph of Section~\ref{3classsec}, $\Q^{\rm irr}$ does not
vanish in the harmonic approximation, i.e., for $\Q^{0}=g^{DW}=0$,
owing to contributions from diagrams involving only the harmonic 
electron–phonon coupling $g$, such as the triangle diagrams in 
Eq.~(\ref{psi-irr}).   

The second irreducible vertex $g^{\rm irr}$ is constructed from 
the diagrams of $\P^{(2)}$ by cutting two $G$-lines, thereby yielding a 
two-$G$-irreducible structure, which is also two-$D$-irreducible by
construction:
\begin{align}
\raisebox{-45.9mm}{\includegraphics[scale=0.385]{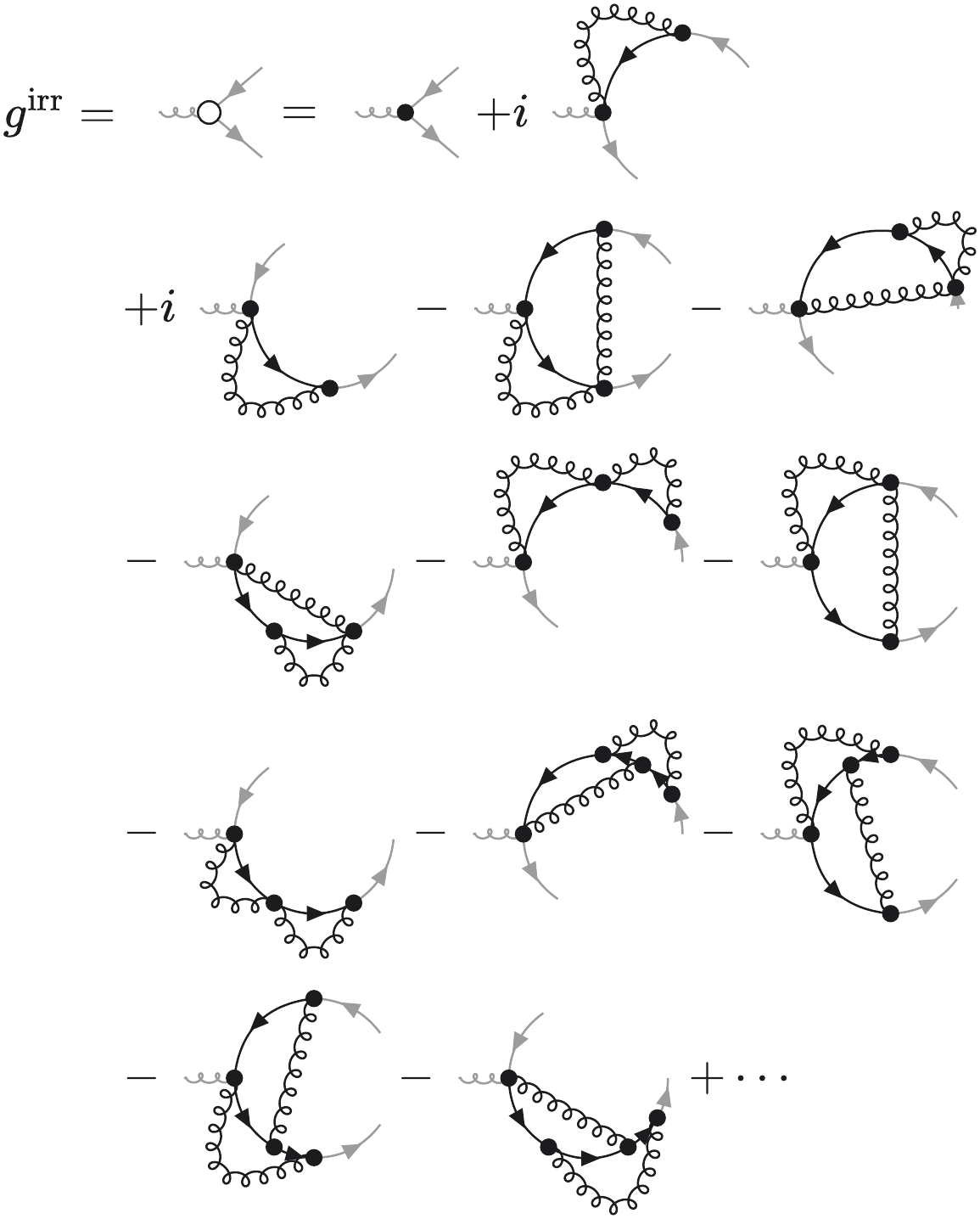}}
\label{girr}
\end{align}
Unlike the e-ph coupling $g$, which is the leading term in the expansion, $g^{\rm irr}$
is nonlocal in space. Notice also that $g^{\rm irr}$ reduces to $g$
if we set the anharmonic coupling $g^{DW}=0$.

Let us finally discuss the irreducible vertex for $\P^{(3)}$.
In the diagrams of $\P^{(3)}$ the external phonon lines are always
attached to  
$g^{DW}$ vertices. Indeed, if the left external line were attached to a $g$ 
(respectively, $\Q^{0}$) vertex, cutting the two $G$-lines (respectively, 
$D$-lines) of that vertex would make the diagram two-$G$-reducible 
(respectively, two-$D$-reducible). Hence, no irreducible vertex other than 
the bare $g^{DW}$ is needed for $\P^{(3)}$.

\subsection{Kernels and Multiparticle Propagators}

\begin{figure}[t]
\centering
\includegraphics[scale=0.385]{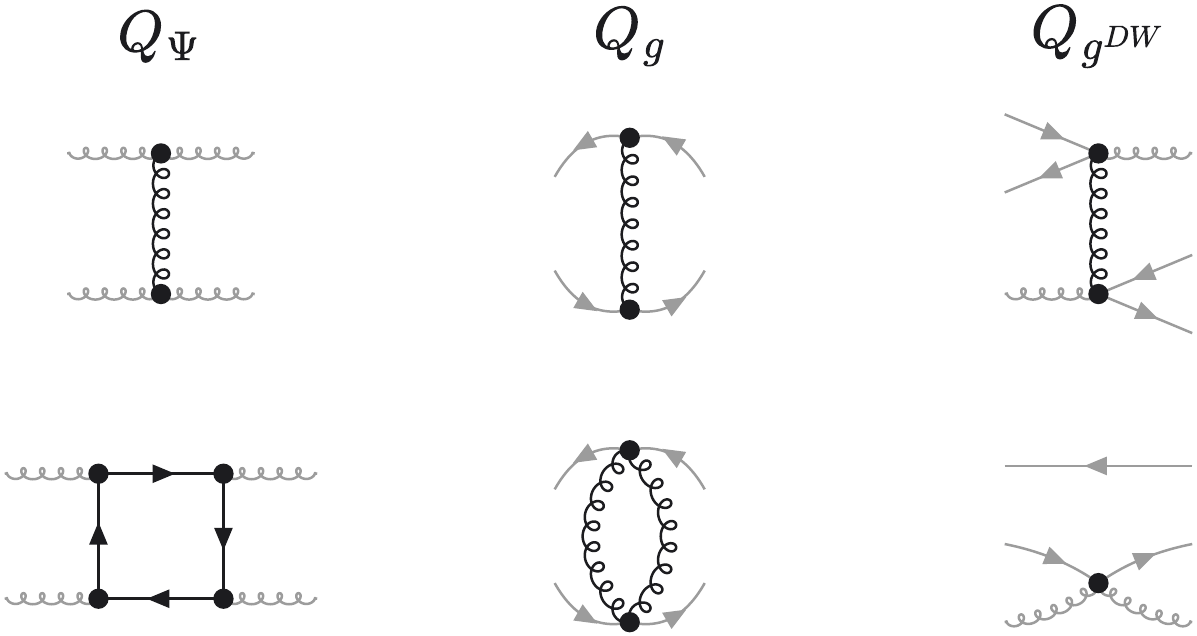}
\caption{Example diagrams of the kernels $Q_{\Psi}$ (left column), 
$Q_{g}$ (central column) and $Q_{g^{DW}}$ (right column). 
The diagrams of $Q_{\Psi}$ have two incoming and two outgoing $D$-lines, 
those of $Q_{g}$ two incoming and two outgoing $G$-lines, and those of 
$Q_{g^{DW}}$ two $G$-lines and one $D$-line entering and exiting. 
The first diagram of $Q_{g^{DW}}$ is connected, while in the second one\nuovo{,} one 
of the three lines is not connected to the other two.}
\label{figQ}
\end{figure}

We introduce the kernels $Q_{\Psi}$, $Q_{g}$, and $Q_{g^{DW}}$,
having the following structures
\begin{align}
\raisebox{-4.6mm}{\includegraphics[scale=0.385]{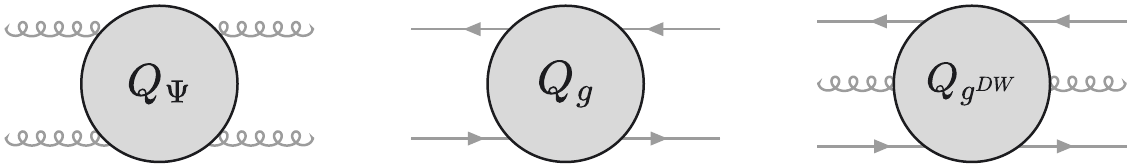}}
\end{align}
\begin{itemize}[leftmargin=*]
\item $Q_{\Psi}$ is the sum of all diagrams with two incoming and two 
outgoing $D$-lines such that $DD\,Q_{\Psi}\,DD$ is two-$D$-irreducible.
\item $Q_{g}$ is the sum of all diagrams with two incoming and two 
outgoing $G$-lines such that $GG\,Q_{g}\,GG$ is two-$G$-irreducible and
two-$D$-irreducible.
\item $Q_{g^{DW}}$ is the sum of all diagrams with two $G$-lines and one 
$D$-line entering and exiting such that $GGD\,Q_{g^{DW}}\,GGD$ 
is two-$G$-one-$D$-irreducible,
two-$G$-irreducible and two-$D$-irreducible.
\end{itemize}

Examples of diagrams of the three kernels are shown in Fig.~\ref{figQ}.
Since $\P$ is proper, all kernels are
also one-$D$-irreducible. As usual, faded lines are used to 
indicate the lines to be attached to the kernel, which are not 
explicitly included in its definition.
We observe that, whenever a diagram for $Q_{g^{DW}}$  contains a faded 
$D$- or $G$-line that is not connected to the rest of the diagram, 
this line represents  $D^{-1}$ 
or $G^{-1}$ respectively. In this case, the diagrammatic structure 
$GGD\,Q_{g^{DW}}\,GGD$ features a phononic or electronic 
propagator extending directly from the leftmost to the rightmost part 
of the diagram.   
For instance, the second diagram of
$Q_{g^{DW}}$ in Fig.~\ref{figQ} has the form 
$Q_{g^{DW}}=i\,G^{-1}g^{DW}$. It follows that
$GGD\,Q_{g^{DW}}\,GGD=i\,G\,(GD\,g^{DW}GD)$,
where the upper channel features a propagator $G$ without any 
scattering events. Sandwiched between two $g^{DW}$ vertices, this 
contribution generates the last diagram for $\P^{(3)}$ in 
Fig.~\ref{Pi2-3fig}.   

We use the kernels to construct the multiparticle propagators 
$L^{DD}=DD+DD\,Q_\Psi L^{DD}$, $L^{GG}=GG+GG\,Q_g L^{GG}$ and
$L^{GGD}=GGD+GGD\,Q_{g^{DW}}L^{GGD}$. The exact phonon self-energy 
in Eq.~(\ref{pidecomp}) can then be written as
\begin{align}
\P=\underbrace{\frac i2\,\Q^{\rm irr}L^{DD}\,\Q^{\rm irr}}_{\P^{(1)}}
\underbrace{-i\,g^{\rm irr}L^{GG}g^{\rm irr}}_{\P^{(2)}}\underbrace{+g^{DW}L^{GGD}g^{DW}}_{\P^{(3)}},
\label{PiL}
\end{align}
or, diagrammatically,
\begin{align}
&\raisebox{-5.0mm}{\includegraphics[scale=0.385]{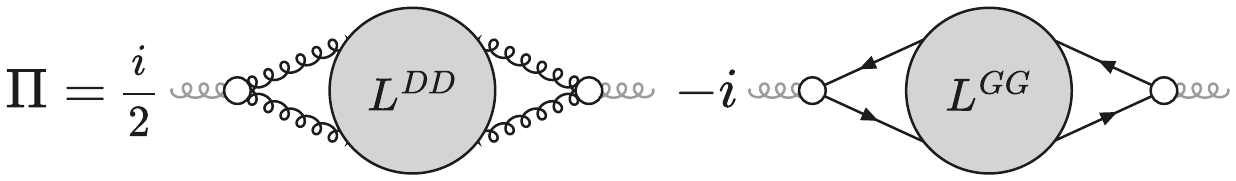}}\nn\\*
&\raisebox{-5.0mm}{\includegraphics[scale=0.385]{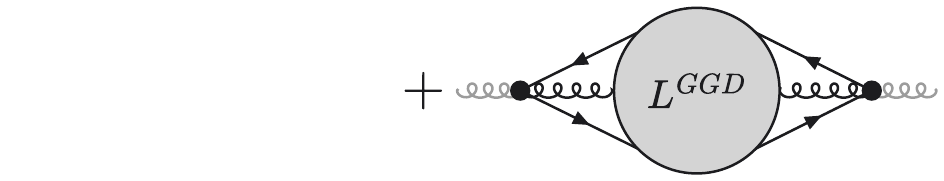}}
\label{PiLdiag}
\end{align}

The Coulomb interaction vertices $v$ do not alter the 
above analysis. In particular, their inclusion
entails both the replacement $gDg\to gDg+v$ in all irreducible 
vertices and kernels, and the appearance of topologically distinct diagrams.
The latter arise because diagrams that are reducible by cutting  
$D$-lines within $gDg$ blocks, and are therefore excluded from two-$D$- and one-$D$-irreducible 
structures, become irreducible when the corresponding block is 
replaced by $v$.

The additional diagrams can be used to screen $g^{\rm irr}$ and 
$g^{DW}$. We define $P^{GG}$ as the sum of all one-$v$-irreducible diagrams of 
$L^{GG}$. Then 
\begin{align}
L^{GG}=P^{GG}-i\,P^{GG}v\,L^{GG}.
\label{RPAL}
\end{align}
Introducing the screened irreducible vertex 
\begin{align}
g^{{\rm irr},s}\equiv(1-i\,v\,L^{GG})\,g^{\rm irr},
\label{screenedgirr}
\end{align}
we can write
\begin{align}
\P^{(2)}=-i\,g^{\rm irr}P^{GG}g^{{\rm irr},s}.
\label{Pi2s}
\end{align}
This expression agrees with the two-$D$-irreducible contribution of the harmonic 
theory~\cite{giustino_electron-phonon_2017,stefanucci_in-and-out_2023}, and reduces to it upon 
setting $\Q^{0}=g^{DW}=0$. In this limit, $g^{\rm irr}=g$, which is local in space. Consequently, 
$-iP^{GG}$ reduces to the two-$D$-irreducible polarization, while $-iL^{GG}$ reduces to 
the two-$D$-irreducible response function. All remaining contributions to the self-energy in the harmonic theory are 
two-$D$-reducible and are contained in the first term of Eq.~(\ref{PiL}).

A similar reasoning applies to $\P^{(3)}$. 
Denoting by $P^{GGD}$ the
one-$D$-one-$v$-irreducible part of $L^{GGD}$, we have
\begin{align}
L^{GGD}=P^{GGD}-i\,P^{GGD}\,v\,D^{-1}L^{GGD}.
\label{RPALGGD}
\end{align}
Introducing the screened Debye--Waller vertex
\begin{align}
g^{DW,s}\equiv(1-i\,v\,D^{-1}L^{GGD})\,g^{DW},
\label{screenDW}
\end{align}
we can write
\begin{align}
\P^{(3)}=g^{DW}P^{GGD}g^{DW,s}.
\label{Pi3s}
\end{align}

\section{Boltzmann Equations}
\label{secBE}

According to Eq.~(\ref{PiL}), cubic 
anharmonicities renormalize the harmonic phonon self-energy due to the 
opening of three-phonon scattering channels as 
well as one-electron–two-phonon scattering channels.  This calls for extending 
traditional Boltzmann equations, which account for three-phonon and 
one-electron–one-phonon processes, to include the 
one-electron–two-phonon process as well. Below we 
derive Boltzmann equations from the {\em ab initio} many-body theory, and 
clarify how the e-ph couplings $g$ and $g^{DW}$ should be screened.

\subsection{Phonons}

Implementing the Mirrored Generalized Kadanoff-Baym 
Ansatz (MGKBA)~\cite{stefanucci_semiconductor_2024,kalvova_dynamical_2023} 
to the {\em ab initio} Kadanoff-Baym 
equations~\cite{stefanucci_in-and-out_2023}, one finds the most 
general form of the equations of motion for the phonon occupations 
$f^{ph}_{\blq\nu}$ in branch $\n$, with momentum $\blq$ 
and energy $\w_{\blq \n}$~\cite{svl-book_2025}:
\begin{align}
\frac{d}{dt}f^{ph}_{\blq\nu}(t)
=\big(f^{ph}_{\blq\nu}(t)+1\big)\Gamma^{ph,<}_{\blq\nu}(t)
-f^{ph}_{\blq\nu}(t)\Gamma^{ph,>}_{\blq\nu}(t)\equiv S^{ph}_{\blq\nu}(t),
\label{eomfph}
\end{align}
with emission and absorption rates
\begin{align}
\Gamma^{ph,\lessgtr}_{\blq\nu}(t)&=
\frac{i}{2\w_{\blq\nu}}\int_0^tdt'\,e^{i\w_{\blq\nu}(t-t')}\,\Pi^{\lessgtr}_{\blq\nu}(t,t')+{\rm c.c.}.
\label{Gammasph}
\end{align}

The Boltzmann equations follow from Eq.~(\ref{eomfph}) when 
approximating the self-energy. For $\Pi^{(1)}$, we evaluate $\Q^{\rm 
irr}$ in the static limit  and approximate $L^{DD}\approx DD$ at 
lowest order. Then, we obtain 
\begin{align}
\Pi^{(1)\lessgtr}_{\blq\nu}(t,t')&=\frac{i}{2}\sum_{\blp\lambda\lambda'} 
\big|\Psi^{\rm irr}_{\blq\nu,\,-\blp\lambda,\,\blp-\blq\lambda'}\big|^2 
D^{\lessgtr}_{\blp\lambda}(t,t')D^{\gtrless}_{\blp-\blq\lambda'}(t',t). 
\label{Pi1B}
\end{align}
Approximations to $\Pi^{(2)}$ and $\Pi^{(3)}$ are more subtle, owing 
to the significant role played by screening effects in the 
e–ph couplings. For $\Pi^{(2)}$, we evaluate $g^{\rm irr}$ in the 
static limit, and approximate $L^{GG}$ using Eq.~(\ref{RPAL}) with 
$P^{GG}=GG$. Then, see also Ref.~\cite{stefanucci_exact_2025},
\begin{align}
L^{GG,\lessgtr}&=\big(1-iL^{GG,R}v\big)P^{GG,\lessgtr}\,\big(1-ivL^{GG,A}\big),
\label{Lskel}
\end{align}
and therefore
\begin{align}
&\Pi^{(2),\lessgtr}_{\blq\nu}(t,t')=-i\sum_{\blk\mu\mu'} \big|
g^{{\rm irr},s}_{-\blq\nu,\mu\mu'}(\blk)\big|^2 G^{\lessgtr}_{\blk\mu}(t,t')
G^{\gtrless}_{\blk-\blq\mu'}(t',t), \label{Pi2B}
\end{align}
where we take into account the definition of screened coupling in 
Eq.~(\ref{screenedgirr}), and we further assume static screening. 
Finally, for $\Pi^{(3)}$ 
we approximate $L^{GGD}$ using Eq.~(\ref{RPALGGD}) with  
$P^{GGD}=GGD$. Then, $L^{GGD}=L^{GG}D$, and therefore 
\begin{align}
L^{GGD,\lessgtr}=L^{GG,\lessgtr}D^{\lessgtr},
\label{LGGDskel}
\end{align}
where $L^{GG,\lessgtr}$ is given in Eq.~(\ref{Lskel}). Inserting this 
result into the last term of Eq.~(\ref{PiL}) and taking into account 
the definition of the screened Debye-Waller coupling in Eq.~(\ref{screenDW}), we find
\begin{align}
\Pi^{(3),\lessgtr}_{\blq\nu}(t,t')&=\sum_{\blp\lambda\blk\mu\mu'} 
\big|g^{DW,s}_{\blq\nu\,-\blp\lambda,\mu\mu'}(\blk)\big|^2 D^{\lessgtr}_{\blp\lambda}(t,t')\nn\\
&\times 
G^{\lessgtr}_{\blk\mu}(t,t')\,G^{\gtrless}_{\blk-\blq+\blp\mu'}(t',t). \label{Pi3B}
\end{align}

In Appendix~\ref{blochapp} we provide details on the evaluation of the 
self-energies in the basis of Bloch states for electrons and normal 
modes for phonons. Here we observe that our treatment of 
screening preserves the positive semidefiniteness  of 
$i\Pi^{(2),\lessgtr}$ and $i\Pi^{(3),\lessgtr}$ in frequency space. 

For $t>t'$ and $\tau=t-t'$ the MGKBA phononic Green's functions read
\begin{subequations}
\label{MGKBA}
\begin{align}
D^{<}_{\blq\nu}(t,t')&=-\frac{i}{2\w_{\blq\nu}}\Big[f^{ph}_{\blq\nu}(t)\,e^{-i\w_{\blq\nu}\tau}
+\big(f^{ph}_{-\blq\nu}(t)+1\big)e^{i\w_{\blq\nu}\tau}\Big],\\
D^{>}_{\blq\nu}(t,t')&=-\frac{i}{2\w_{\blq\nu}}\Big[\big(f^{ph}_{\blq\nu}(t)+1\big)e^{-i\w_{\blq\nu}\tau}
+f^{ph}_{-\blq\nu}(t)\,e^{i\w_{\blq\nu}\tau}\Big].
\end{align}
\end{subequations}
Similarly, the MGKBA electronic Green's functions read
\begin{subequations}
\label{MGKBA}
\begin{align}
G^{<}_{\blk\mu}(t,t')&=i\,e^{-i\varepsilon_{\blk\mu}\tau}f^{el}_{\blk\mu}(t),\\
G^{>}_{\blk\mu}(t,t')&=i\,e^{-i\varepsilon_{\blk\mu}\tau}\big(f^{el}_{\blk\mu}(t)-1\big),
\end{align}
\end{subequations}
where $f^{el}_{\blk\mu}$ and $\varepsilon_{\blk\mu}$ are the  
occupation and energy of the electronic Bloch state with 
momentum $\blk$ in band $\m$.
The components with arguments $(t',t)$ follow from
$X^{\lessgtr}(t',t)=-[X^{\lessgtr}(t,t')]^*$, $X=G,D$. 

Using the MGKBA Green's functions and the approximate self-energies $\P^{(i)}$
we can evaluate the scattering term 
$S^{ph}_{\blq\nu}$ in Eq.~(\ref{eomfph}). We denote by $S^{ph,(i)}_{\blq\nu}$   
the contribution to $S^{ph}_{\blq\nu}$ given by $\P^{(i)}$, so that 
\begin{align}
S^{ph}_{\blq\nu}=S^{ph,(1)}_{\blq\nu}+S^{ph,(2)}_{\blq\nu}+S^{ph,(3)}_{\blq\nu}.
\end{align}
Since the Green's
functions consist of phase factors depending on $\tau=t-t'$ 
multiplied by occupation factors at time
$t$, the rates in Eqs.~(\ref{Gammasph}) can be expressed as sums of terms of the form
$|{\rm vertex}|^2\times({\rm occupations})\times\int_0^td\tau\,e^{iE\tau}+{\rm c.c.}$,
with $E$ the energy balance associated with the corresponding process. 
Extending the integration limit to $\iif$, we obtain
$\int_0^{t\to\iif}d\tau\,e^{iE\tau}=\pi\delta(E)+i\callP(1/E)$, so that each term,
together with its complex conjugate, yields $2\pi\delta(E)$.
Consequently, the rates become local in time, and energy is conserved 
in each scattering process. The final outcome is   
\begin{widetext}
\begin{align}
S^{ph,(1)}_{\blq\nu}{}&=\frac{\pi}{8\w_{\blq\nu}}\sum_{\blp\lambda\lambda'}
\frac{\big|\Psi^{\rm irr}_{\blq\nu,\,-\blp\lambda,\,\blp-\blq\lambda'}\big|^2}{\w_{\blp\lambda}\w_{\blp-\blq\lambda'}}
\Big\{\delta(\w_{\blq\nu}-\w_{\blp\lambda}+\w_{\blp-\blq\lambda'})
\Big[\big(f^{ph}_{\blq\nu}+1\big)f^{ph}_{\blp\lambda}\big(f^{ph}_{\blp-\blq\lambda'}+1\big)
-f^{ph}_{\blq\nu}\big(f^{ph}_{\blp\lambda}+1\big)f^{ph}_{\blp-\blq\lambda'}\Big]\nn\\
&+\delta(\w_{\blq\nu}-\w_{\blp\lambda}-\w_{\blp-\blq\lambda'})
\Big[\big(f^{ph}_{\blq\nu}+1\big)f^{ph}_{\blp\lambda}f^{ph}_{\blq-\blp\lambda'}
-f^{ph}_{\blq\nu}\big(f^{ph}_{\blp\lambda}+1\big)\big(f^{ph}_{\blq-\blp\lambda'}+1\big)\Big]\nn\\
&+\delta(\w_{\blq\nu}+\w_{\blp\lambda}-\w_{\blp-\blq\lambda'})
\Big[\big(f^{ph}_{\blq\nu}+1\big)\big(f^{ph}_{-\blp\lambda}+1\big)f^{ph}_{\blq-\blp\lambda'}
-f^{ph}_{\blq\nu}f^{ph}_{-\blp\lambda}\big(f^{ph}_{\blq-\blp\lambda'}+1\big)\Big]\Big\},
\label{S1}\\[4pt]
S^{ph,(2)}_{\blq\nu}{}&=\frac{\pi}{\w_{\blq\nu}}\sum_{\blk\mu\mu'}
\big|g^{{\rm irr},s}_{-\blq\nu,\mu\mu'}(\blk)\big|^2
\delta(\varepsilon_{\blk\mu}-\varepsilon_{\blk-\blq\mu'}-\w_{\blq\nu})
\Big[\big(f^{ph}_{\blq\nu}+1\big)f^{el}_{\blk\mu}\big(1-f^{el}_{\blk-\blq\mu'}\big)
-f^{ph}_{\blq\nu}\big(1-f^{el}_{\blk\mu}\big)f^{el}_{\blk-\blq\mu'}\Big],
\label{S2}\\[4pt]
S^{ph,(3)}_{\blq\nu}{}&=\frac{\pi}{2\w_{\blq\nu}}\sum_{\blp\lambda\blk\mu\mu'}
\frac{\big|g^{DW,s}_{\blq\nu\,-\blp\lambda,\mu\mu'}(\blk)\big|^2}{\w_{\blp\lambda}}\nn\\
&\times\Big\{\delta(\varepsilon_{\blk-\blq+\blp\mu'}-\varepsilon_{\blk\mu}+\w_{\blq\nu}-\w_{\blp\lambda})
\Big[\big(f^{ph}_{\blq\nu}+1\big)f^{ph}_{\blp\lambda}f^{el}_{\blk\mu}\big(1-f^{el}_{\blk-\blq+\blp\mu'}\big)
-f^{ph}_{\blq\nu}\big(f^{ph}_{\blp\lambda}+1\big)\big(1-f^{el}_{\blk\mu}\big)f^{el}_{\blk-\blq+\blp\mu'}\Big]\nn\\
&\phantom{\times\Big\{}+\delta(\varepsilon_{\blk-\blq+\blp\mu'}-\varepsilon_{\blk\mu}+\w_{\blq\nu}+\w_{\blp\lambda})
\Big[\big(f^{ph}_{\blq\nu}+1\big)\big(f^{ph}_{-\blp\lambda}+1\big)f^{el}_{\blk\mu}\big(1-f^{el}_{\blk-\blq+\blp\mu'}\big)
-f^{ph}_{\blq\nu}f^{ph}_{-\blp\lambda}\big(1-f^{el}_{\blk\mu}\big)f^{el}_{\blk-\blq+\blp\mu'}\Big]\Big\}.
\label{S3}
\end{align}
\end{widetext}

This result generalizes the traditional Boltzmann equations in 
several ways. First, in the three-phonon scattering term 
$S^{ph,(1)}$, the static coupling $\Q^{\rm irr}$ incorporates 
phonon-induced corrections to the purely electronic coupling 
$\Q^{BO}$. Equation~(\ref{psi-irr}) provides a diagrammatic expansion 
that allows these phononic corrections to be included systematically. 
Second, the anharmonic e–ph coupling $g^{DW}$ renormalizes the harmonic 
e–ph coupling $g$ in $S^{ph,(2)}$, see Eq.~(\ref{girr}), giving rise to an 
irreducible coupling $g^{\rm irr}$ that is nonlocal in space. Third, 
a new scattering term, $S^{ph,(3)}$, emerges when cubic anharmonicity 
is treated consistently.    

\subsection{Electrons}

\begin{figure*}[tb]
\centering
\includegraphics[scale=0.385]{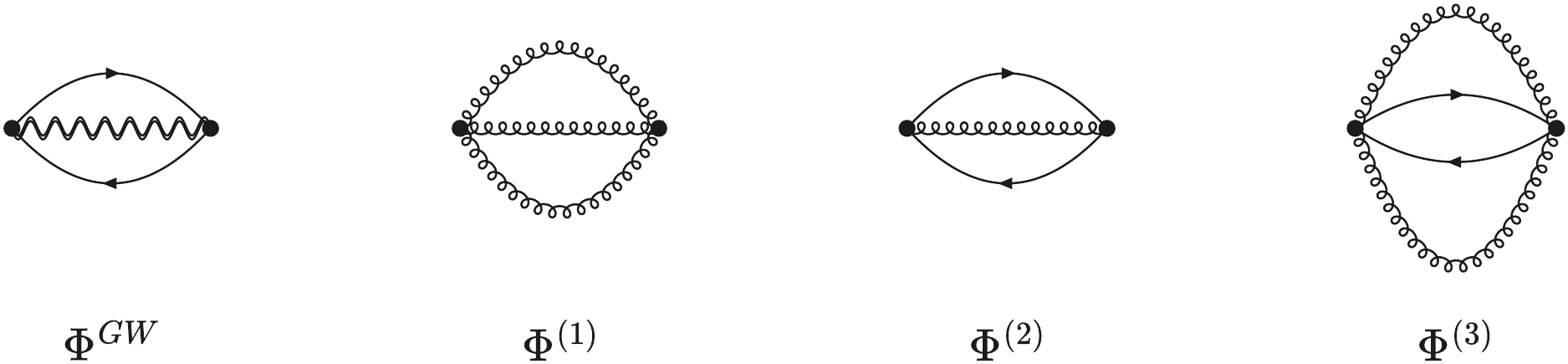}
\caption{$\Phi$-diagrams of the conserving approximation. The double
wavy line is the screened Coulomb interaction $W$; the vertices of
$\Phi^{(1)}$, $\Phi^{(2)}$ and $\Phi^{(3)}$ are $\Psi$, $g$ and
$g^{DW}$, respectively.}
\label{figphi}
\end{figure*}

Within the $\F$-derivable many-body framework of 
Baym~\cite{baym_self-consistent_1962,almbladh_variational_1999,svl-book_2025}, 
the fundamental conservation laws are guaranteed provided that the 
following two conditions are {\em simultaneously} satisfied:
\begin{itemize}
\item The phononic self-energy is obtained as the functional derivative of a 
functional $\F[D,G]$, which depends on both $D$ and $G$, with respect to $D$: 
$\P=2\d\F/\d D$.
\item The electronic self-energy is obtained as the functional derivative of the 
{\em same} functional with respect to $G$: $\S=\d\F/\d G$.
\end{itemize}
It is straightforward to verify that the self-energies in 
Eqs.~(\ref{Pi1B}), (\ref{Pi2B}) and (\ref{Pi3B}) are separately 
$\F$-derivable, where the $\Phi$-diagrams $\Phi^{(1)}$,
$\Phi^{(2)}$ and $\Phi^{(3)}$ are illustrated in Fig.~\ref{figphi}: 
$\P^{(i)}=2\d\Phi^{(i)}/\d D$.

The electronic self-energy can be derived diagrammatically from the 
$\F$-diagrams in Fig.~\ref{figphi}.   
Since $\Phi^{(1)}$ is independent of $G$, it does not contribute to 
$\S$. The derivative of $\Phi^{(2)}$ with respect to $G$ yields the 
Fan-Migdal-like self-energy
\begin{align}
\Sigma^{FM,\lessgtr}_{\blk\mu}(t,t')=i\sum_{\blq\nu\mu'} 
\big|g^{{\rm irr},s}_{-\blq\nu,\mu\mu'}(\blk)\big|^2 D^{\lessgtr}_{\blq\nu}(t,t')
G^{\lessgtr}_{\blk-\blq\mu'}(t,t'), 
\label{SFMB}
\end{align}
The only difference between Eq.~(\ref{SFMB}) and the traditional 
Fan-Migdal (FM) self-energy lies in the e-ph coupling: $g^{\rm irr}$ 
differs from  
the harmonic coupling $g$ by anharmonic corrections arising from 
$g^{DW}$, see Eq.~(\ref{girr}).

We already pointed out that the consistent treatment of cubic 
anharmonicity leads to $\P^{(3)}$ and hence to 
a new phononic scattering term, see Eq.~(\ref{S3}). As $\P^{(3)}$ is derivable from 
$\Phi^{(3)}$, consistency requires the emergence of a corresponding 
new scattering channel in the electronic sector. Denoting by $\S^{DW}$ the 
functional derivative of $\F^{(3)}$ with respect to $G$ we find
\begin{align}
&\Sigma^{DW,\lessgtr}_{\blk\mu}(t,t')=-\frac{1}{2}\sum_{\blq\nu\blp\lambda\mu'} 
\big|g^{DW,s}_{\blq\nu\,\blp\lambda,\mu\mu'}(\blk)\big|^2 D^{\lessgtr}_{\blq\nu}(t,t')\nn\\
&\quad\times D^{\lessgtr}_{\blp\lambda}(t,t')\,G^{\lessgtr}_{\blk-\blq-\blp\mu'}(t,t').
\label{SANB}
\end{align}
We refer the reader to Appendix~\ref{blochapp} for the derivation of 
$\S^{FM}$ and $\S^{DW}$ in momentum space.

As for the phonons, the most general equations of motion for the 
electronic occupations are obtained by evaluating the Green's 
functions entering the Kadanoff–Baym equations at the MGKBA level:    
\begin{align}
\frac{d}{dt}f^{el}_{\blk\mu}(t)=
\big(1-f^{el}_{\blk\mu}(t)\big)\Gamma^{el,<}_{\blk\mu}(t)-
f^{el}_{\blk\mu}(t)\Gamma^{el,>}_{\blk\mu}(t)\equiv S^{el}_{\blk\mu}(t),
\end{align}
with emission and absorption rates
\begin{align}
\Gamma^{el,\gtrless}_{\blk\mu}(t)&=\pm
i\int_0^tdt'\,e^{i\varepsilon_{\blk\mu}(t-t')}\,
\Sigma^{\gtrless}_{\blk\mu}(t,t')+{\rm c.c.}   
\label{Gammasel}
\end{align}
Inserting Eqs.~(\ref{SFMB}) and (\ref{SANB}) into 
Eq.~(\ref{Gammasel}) we find 
\begin{align}
S^{el}_{\blk\mu}=S^{el,FM}_{\blk\mu}+S^{el,DW}_{\blk\mu}
\end{align}
where 
\begin{widetext}
\begin{align}
S^{el,FM}_{\blk\mu}={}&\sum_{\blq\nu\mu'}\frac{\pi}{\w_{\blq\nu}}
\big|g^{{\rm irr},s}_{-\blq\nu,\mu\mu'}(\blk)\big|^2
\Big\{\delta(\varepsilon_{\blk\mu}-\varepsilon_{\blk-\blq\mu'}-\w_{\blq\nu})
\Big[\big(1-f^{el}_{\blk\mu}\big)f^{el}_{\blk-\blq\mu'}f^{ph}_{\blq\nu}
-f^{el}_{\blk\mu}\big(1-f^{el}_{\blk-\blq\mu'}\big)\big(f^{ph}_{\blq\nu}+1\big)\Big]\nn\\
&+\delta(\varepsilon_{\blk\mu}-\varepsilon_{\blk-\blq\mu'}+\w_{\blq\nu})
\Big[\big(1-f^{el}_{\blk\mu}\big)f^{el}_{\blk-\blq\mu'}\big(f^{ph}_{-\blq\nu}+1\big)
-f^{el}_{\blk\mu}\big(1-f^{el}_{\blk-\blq\mu'}\big)f^{ph}_{-\blq\nu}\Big]\Big\},
\label{SelFM}\\
S^{el,DW}_{\blk\mu}={}&\frac{\pi}{4}\sum_{\blq\nu\blp\lambda\mu'}
\frac{\big|g^{DW,s}_{\blq\nu\,\blp\lambda,\mu\mu'}(\blk)\big|^2}{\w_{\blq\nu}\w_{\blp\lambda}}\nn\\
&\times\Big\{\delta(\varepsilon_{\blk\mu}-\varepsilon_{\blk-\blq-\blp\mu'}-\w_{\blq\nu}-\w_{\blp\lambda})
\Big[\big(1-f^{el}_{\blk\mu}\big)f^{el}_{\blk-\blq-\blp\mu'}f^{ph}_{\blq\nu}f^{ph}_{\blp\lambda}
-f^{el}_{\blk\mu}\big(1-f^{el}_{\blk-\blq-\blp\mu'}\big)\big(f^{ph}_{\blq\nu}+1\big)\big(f^{ph}_{\blp\lambda}+1\big)\Big]\nn\\
&\phantom{\times\Big\{}+\delta(\varepsilon_{\blk\mu}-\varepsilon_{\blk-\blq-\blp\mu'}-\w_{\blq\nu}+\w_{\blp\lambda})
\Big[\big(1-f^{el}_{\blk\mu}\big)f^{el}_{\blk-\blq-\blp\mu'}f^{ph}_{\blq\nu}\big(f^{ph}_{-\blp\lambda}+1\big)
-f^{el}_{\blk\mu}\big(1-f^{el}_{\blk-\blq-\blp\mu'}\big)\big(f^{ph}_{\blq\nu}+1\big)f^{ph}_{-\blp\lambda}\Big]\nn\\
&\phantom{\times\Big\{}+\delta(\varepsilon_{\blk\mu}-\varepsilon_{\blk-\blq-\blp\mu'}+\w_{\blq\nu}-\w_{\blp\lambda})
\Big[\big(1-f^{el}_{\blk\mu}\big)f^{el}_{\blk-\blq-\blp\mu'}\big(f^{ph}_{-\blq\nu}+1\big)f^{ph}_{\blp\lambda}
-f^{el}_{\blk\mu}\big(1-f^{el}_{\blk-\blq-\blp\mu'}\big)f^{ph}_{-\blq\nu}\big(f^{ph}_{\blp\lambda}+1\big)\Big]\nn\\
&\phantom{\times\Big\{}+\delta(\varepsilon_{\blk\mu}-\varepsilon_{\blk-\blq-\blp\mu'}+\w_{\blq\nu}+\w_{\blp\lambda})
\Big[\big(1-f^{el}_{\blk\mu}\big)f^{el}_{\blk-\blq-\blp\mu'}\big(f^{ph}_{-\blq\nu}+1\big)\big(f^{ph}_{-\blp\lambda}+1\big)
-f^{el}_{\blk\mu}\big(1-f^{el}_{\blk-\blq-\blp\mu'}\big)f^{ph}_{-\blq\nu}f^{ph}_{-\blp\lambda}\Big]\Big\},
\label{SelAN}
\end{align}
\end{widetext}

The scattering terms $S^{el,DW}$ and $S^{ph,(3)}$ are the main result of this
section. They describe electron scattering processes involving the 
emission or absorption of two phonons, mediated by the screened 
Debye–Waller coupling. To the best of our knowledge, the impact of 
these processes on nonequilibrium carrier and phonon relaxation has 
yet to be assessed. 

The electronic sector also includes Coulomb scattering processes. The 
corresponding scattering rates are obtained from the $GW$ 
self-energy, which is generated by the functional derivative of 
$\F^{GW}$ shown in Fig.~\ref{figphi}. For a fixed electronic 
quasimomentum $\blk$, the computational cost of evaluating the $GW$ 
scattering rates scales quadratically with the number of 
$k$-points~\cite{stefanucci_semiconductor_2024}. Such rates have 
recently been implemented in a fully {\em ab initio} 
framework~\cite{mocatti_nonequilibrium_2026}. Note that the 
scattering rates in $S^{el,DW}$ and $S^{ph,(3)}$ exhibit the same 
quadratic scaling as that of the $GW$ ones. This suggests 
that their numerical implementation is 
feasible, although the actual computational cost depends on the 
prefactors associated with phonon and band 
indices.

\section{Conclusions}
\label{consec}

We have extended the {\em ab initio} theory of electrons and phonons to 
include cubic anharmonicity. Expanding the full electron-nuclear 
Hamiltonian around equilibrium, we obtained a Hamiltonian in which 
the dynamical matrix and the three-phonon coupling are the bare ones 
at frozen electrons, and no BO quantity appears. 
We derived the exact relations between bare and BO couplings in terms 
of the linear and quadratic density response functions at clamped 
nuclei. These relations show that the textbook Hamiltonian leads to 
multiple counting of diagrams beyond leading order, and that even at 
leading order it reproduces the {\em ab initio} theory only in the static 
limit.  We then resummed the phonon 
self-energy in terms of irreducible vertices and kernels, 
and showed that a consistent treatment of cubic anharmonicity requires 
three contributions: phonon-phonon scattering, 
electron-phonon scattering, and a third one due to the Debye-Waller 
coupling. Within a static 
approximation for the irreducible vertices and the screening, we 
derived Boltzmann equations for phonons and electrons that include 
this additional channel. Its computational cost scales quadratically 
with the number of $k$-points, as do the $GW$ scattering rates, and 
its numerical implementation is deferred to future work.                 

Several other extensions of the present framework 
are also left for future investigations. The inclusion of quartic 
anharmonicity, which is essential near dynamical instabilities, can 
be treated along the same lines. Retaining the frequency dependence 
of the irreducible vertices and of the screening, which should be 
most relevant in metals and narrow-gap systems, would go beyond the 
static approximation. Relaxing the assumption that electronic bands 
and phonon branches remain good quantum numbers would give access to 
coherences between 
modes~\cite{taj_microscopic_2009,rosati_derivation_2014,xu_ab-initio_2021}.  
Finally, the {\em ab initio} equation for coherent phonons derived in the 
harmonic case~\cite{stefanucci_first-principles_2025} can be extended 
to include cubic anharmonicity. 
                       
We hope that the present work will provide a useful basis for 
future investigations of anharmonic effects from first principles, 
foster the development of reliable approximation strategies, and 
contribute to the advancement of computational tools needed to 
address the increasingly complex physics of emerging materials and 
ultrafast experiments.         

\acknowledgments

We acknowledge funding 
from INFN through project TIME2QUEST and
from European Research Council MSCA-ITN TIMES under grant agreement 
101118915.

\appendix

\section{Self-energies in quasi-momentum space}
\label{blochapp}

We evaluate the irreducible couplings and screening in the static 
limit. Then, in the original basis we have 
\begin{align}
&\Pi^{(1),\lessgtr}_{i\alpha i'\alpha'}(t,t')=
\frac{i}{2}\sum_{j\beta k\gamma}\sum_{j'\beta'k'\gamma'} 
\Psi^{\rm irr\ast}_{i\alpha j\beta k\gamma}
\nn\\
&\quad\times 
D^{\lessgtr}_{j\beta j'\beta'}(t,t') D^{\gtrless}_{k'\gamma'k\gamma}(t',t)\,\Psi^{\rm irr}_{i'\alpha'j'\beta'k'\gamma'}, 
\label{Pi1scr}\\
&\Pi^{(2),\lessgtr}_{i\alpha i'\alpha'}(t,t')=-i\int d\blx_1d\blx_1'd\blx_2d\blx_2'\,
g^{{\rm irr},s\ast}_{i\alpha}(\blx_1',\blx_1)\nn\\
&\quad\times G^{\lessgtr}(\blx_1t;\blx_2t')\,G^{\gtrless}(\blx_2't';\blx_1't)\,
g^{{\rm irr},s}_{i'\alpha'}(\blx_2',\blx_2), 
\label{Pi2scr}\\
&\Pi^{(3),\lessgtr}_{i\alpha i'\alpha'}(t,t')=
\sum_{j\beta j'\beta'}\int d\blx_1d\blx_2\; g^{DW,s\ast}_{i\alpha j\beta}(\blx_1) \nn\\
&\quad\times 
\,G^{\lessgtr}(\blx_1t;\blx_2t')\,G^{\gtrless}(\blx_2 t';\blx_1 t) D^{\lessgtr}_{j\beta j'\beta'}(t,t')\,
g^{DW,s}_{i'\alpha'j'\beta'}(\blx_2). \label{Pi3scr}
\end{align}

Let the crystallographic lattice vectors be 
$\bla_{1},\bla_{2},\bla_{3}$, and consider a crystal comprising 
$N_{\alpha}$ unit cells along each lattice vector $\bla_{\alpha}$; 
the total number of unit cells is therefore $N=N_{1}N_{2}N_{3}$. We 
label the nuclei by $i=\mathbf{n}s$, where 
$\mathbf{n}=(n_{1},n_{2},n_{3})$ is a vector of integers identifying 
the unit cell centered at 
$\blR^{0}_{\bln}=\sum_{\alpha}n_{\alpha}\bla_{\alpha}$, and $s$ 
specifies the nucleus of mass $M_{s}$ and charge $Z_{s}$ 
within that unit cell. Imposing Born–von Karman 
boundary conditions after $N_{\a}$ cells along $\bla_{\alpha}$, 
we expand the nuclear displacements in terms of 
normal modes according to          
$\hat U_{\mathbf{n}s\alpha}=\sum_{\blq\nu}\vf^{ph}_{\blq\nu,\mathbf{n}s\alpha}\hat U_{\blq\nu}$, with     
\begin{align}
\vf^{ph}_{\blq\nu,\mathbf{n}s\alpha}=\frac{e^{i\blq\cdot\mathbf{n}}\,
\eta^\nu_{s\alpha}(\blq)}{\sqrt{M_sN}}, 
\qquad \eta^\nu_{s\alpha}(-\blq)=\eta^{\nu\ast}_{s\alpha}(\blq). \label{A1}
\end{align}
The components of the vectors $\blq=(q_{1},q_{2},q_{3})$ satisfy
$-\pi<q_\a\leq\pi$ and $q_\a=2\pi m_\a/N_{\a}$ with $m_\a$
integers. The unit vectors
$\eta^\nu_{s\alpha}(\blq)$ are the normal modes
of the mass-weighted BO dynamical matrix; from Eq.~(\ref{A1}) it follows 
that  $\vf^{ph}_{-\blq\nu,\mathbf{n}s\alpha}=\vf^{ph\ast}_{\blq\nu,\mathbf{n}s\alpha}$. 

For the electrons, we write the spatial coordinate as
$\mathbf r=\mathbf R^{0}_{\mathbf n}+\mathbf u$, where
$\mathbf u$ denotes the position inside the cell.
Accordingly, we define $\blx=(\mathbf r,\sigma)=(\mathbf n,\mathbf 
u,\sigma)$, so that the integration measure becomes $\int 
d\blx=\sum_{\mathbf n\sigma}\int d\mathbf u$, where the integral over 
$\mathbf u$ extends over a single unit cell. We expand the 
electronic field operators as 
$\hat{\q}(\blx)=\sum_{\blk\m}\vf^{el}_{\blk\mu}(\blx)\hat{d}_{\blk\m}$ 
where 
\begin{align}
\vf^{el}_{\blk\mu}(\blx)=\frac{1}{\sqrt N}\,e^{i\blk\cdot\mathbf n}
\,u_{\blk\mu}(\mathbf u,\sigma). \label{Bloch}
\end{align}
The vectors $\blk$ span the same set as the vectors $\blq$. 
The periodic functions 
$u_{\blk\mu}(\mathbf u,\sigma)$ are the eigenfunctions of the Bloch 
Hamiltonian in the unit cell.

If the many-body state has the same lattice periodicity as the 
Hamiltonian, then the Green's functions can be expanded as
\begin{align}
D_{j\beta j'\beta'}(z,z')&=\sum_{\blq\n\n'}\vf_{\blq\n,j\beta}
\,D_{\blq\n\n'}(z,z')\,\vf^*_{\blq\n',j'\beta'},\label{C2g}\\
G(\blx z;\blx'z')&=\sum_{\blk\mu\mu'}\vf_{\blk\mu}(\blx)\,
G_{\blk\mu\mu'}(z,z')\,\vf^*_{\blk\mu'}(\blx'),\label{C1g}
\end{align}
with the inverse relations
\begin{align}
D_{\blq\n\n'}(z,z')&=\sum_{j\beta j'\beta'}M_jM_{j'}\,
\vf^*_{\blq\n,j\beta}\,D_{j\beta j'\beta'}(z,z')\,\vf_{\blq\n',j'\beta'},
\label{C2i}
\\
G_{\blk\mu\mu'}(z,z')&=\int d\blx d\blx'\,\vf^*_{\blk\mu}(\blx)\,
G(\blx z;\blx'z')\,\vf_{\blk\mu'}(\blx'),\label{C1i}
\end{align}
where $M_i=M_s$ for $i=\mathbf{n}s$. The self-energies in 
Eqs.~(\ref{Pi1scr}-\ref{Pi3scr}) are therefore expanded as in 
Eq.~(\ref{C2g}) with $\vf_{\blq\n,j\beta}\to 
M_{j}\vf_{\blq\n,j\beta}$.

Henceforth, we assume that the phonon branch 
$\n$ and electronic band $\m$ remain good quantum numbers even out 
of equilibrium, so that $G_{\blk\mu\mu'}=\d_{\m\m'}G_{\blk\mu}$,
$D_{\blq\n\n'}=\d_{\n\n'}D_{\blq\n}$ and the like for the 
self-energies. Inserting Eqs.~(\ref{C2g}) 
and (\ref{C1g}) into the inverse relations $\P^{(i)}_{\blq\n}$ of the 
self-energies in 
Eqs.~(\ref{Pi1scr}-\ref{Pi3scr}), we are left 
with the evaluation of the following sums and integrals
(summation over repeated indices and integration over repeated 
variables is implied)
\begin{align}
\vf^{ph}_{\blq\nu,i\alpha}\vf^{ph}_{\blq'\nu',j\beta}\vf^{ph}_{\blq''\nu'',k\gamma}\,
\Psi^{\rm irr}_{i\alpha j\beta k\gamma}&=\delta_{\blq+\blq'+\blq'',\mathbf 0}\,
\nn\\&\times\Psi^{\rm irr}_{\blq\nu,\blq'\nu',\blq''\nu''},
\label{A4}
\end{align}
\begin{align}
\vf^{ph}_{\blq\nu,i\alpha}
g^{{\rm irr},s}_{i\alpha}(\blx',\blx)\,
\vf^{el*}_{\blk\mu}(\blx)\vf^{el}_{\blk'\mu'}(\blx')&=
\delta_{\blk',\blk-\blq}
\nn\\&\times g^{{\rm irr},s}_{-\blq\nu,\mu\mu'}(\blk),\label{A2}
\end{align}
\begin{align}
\vf^{ph}_{\blq\nu,i\alpha}
\vf^{ph}_{\blq'\nu',j\beta}
\,g^{DW,s}_{i\alpha j\beta}(\blx)
\vf^{el*}_{\blk\mu}(\blx)\vf^{el}_{\blk'\mu'}(\blx)&=\delta_{\blk',\blk-\blq-\blq'}
\nn\\&\times g^{DW,s}_{\blq\nu\,\blq'\nu',\mu\mu'}(\blk).\label{A3}
\end{align}
The Kronecker deltas follow from  invariance under lattice
translations. The above equations provide an implicit definition of the 
couplings in momentum space and, at the same time, establish 
Eqs.~(\ref{Pi1B}), (\ref{Pi2B}) and (\ref{Pi3B}).

In a similar way we can derive the expression for the electronic 
self-energies in momentum space. The functional derivative of the 
diagrams $\F^{(2)}$ and $\F^{(3)}$ with respect to $G^{\gtrless}(\blx 
t; \blx' t')$ yields
\begin{align}
&\Sigma^{FM,\lessgtr}(\blx t;\blx't')=i\sum_{i\alpha j\beta}
\int d\blx_1d\blx_2\,g^{{\rm irr},s}_{i\alpha}(\blx_1,\blx)\nn\\
&\quad\times G^{\lessgtr}(\blx_1t;\blx_2t')\,
D^{\lessgtr}_{i\alpha j\beta}(t,t')\,
g^{{\rm irr},s\ast}_{j\beta}(\blx_2,\blx'),
\label{SFM}
\\
&\Sigma^{DW,\lessgtr}(\blx t;\blx't')=-\frac{1}{2}\sum_{i\alpha j\beta}
\sum_{i'\alpha'j'\beta'}g^{DW,s}_{i\alpha 
j\beta}(\blx)\,\nn\\
&\quad\times G^{\lessgtr}(\blx t;\blx' t')\,
D^{\lessgtr}_{i\alpha i'\alpha'}(t,t')D^{\lessgtr}_{j\beta j'\beta'}(t,t')\,
g^{DW,s\ast}_{i'\alpha'j'\beta'}(\blx').
\label{SAN}
\end{align}
Using the inverse relation Eq.~(\ref{C1i}) for the self-energy, 
expanding $D$ and $G$ like in Eqs.~(\ref{C2g},\ref{C1g}) and taking into 
account the definition of the couplings in momentum space, see 
Eqs.~(\ref{A4}-\ref{A3}), we recover Eqs.~(\ref{SFMB}) and (\ref{SANB}).


%

\end{document}